\documentclass[amsmath,showpacs,nofootinbib,11pt,superscriptaddress]{revtex4-2}
\usepackage{graphicx}
\usepackage{dcolumn}
\usepackage{bm}
\usepackage{subcaption}
\usepackage{color} 
\usepackage{slashed}
\usepackage{float}
\usepackage{amsfonts}
\usepackage{multirow}
\begin{document}
\newcommand{\overlr}{\stackrel{\leftrightarrow}{\partial}}
\newcommand{\hs}{\hspace*{0.5cm}}
\newcommand{\vs}{\vspace*{0.5cm}}
\newcommand{\be}{\begin{equation}}
\newcommand{\ee}{\end{equation}}
\newcommand{\bea}{\begin{eqnarray}}
\newcommand{\eea}{\end{eqnarray}}
\newcommand{\beal}{\begin{align}}
\newcommand{\eeal}{\end{align}}
\newcommand{\ben}{\begin{enumerate}}
\newcommand{\een}{\end{enumerate}}
\newcommand{\bde}{\begin{widetext}}
\newcommand{\ede}{\end{widetext}}
\newcommand{\nn}{\nonumber}
\newcommand{\crn}{\nonumber \\}
\newcommand{\Tr}{\mathrm{Tr}}
\newcommand{\non}{\nonumber}
\newcommand{\noi}{\noindent}
\newcommand{\al}{\alpha}
\newcommand{\la}{\lambda}
\newcommand{\bet}{\beta}
\newcommand{\ga}{\gamma}
\newcommand{\va}{\varphi}
\newcommand{\om}{\omega}
\newcommand{\pa}{\partial}
\newcommand{\+}{\dagger}
\newcommand{\fr}{\frac}
\newcommand{\bc}{\begin{center}}
\newcommand{\ec}{\end{center}}
\newcommand{\Ga}{\Gamma}
\newcommand{\de}{\delta}
\newcommand{\De}{\Delta}
\newcommand{\ep}{\epsilon}
\newcommand{\varep}{\varepsilon}
\newcommand{\ka}{\kappa}
\newcommand{\La}{\Lambda}
\newcommand{\si}{\sigma}
\newcommand{\Si}{\Sigma}
\newcommand{\ta}{\tau}
\newcommand{\up}{\upsilon}
\newcommand{\Up}{\Upsilon}
\newcommand{\ze}{\zeta}
\newcommand{\ps}{\psi}
\newcommand{\Ps}{\Psi}
\newcommand{\ph}{\phi}
\newcommand{\vph}{\varphi}
\newcommand{\Ph}{\Phi}
\newcommand{\Om}{\Omega}
\newcommand{\AdrHEPC}{Phenikaa Institute for Advanced Study, Phenikaa University, Duong Noi, Hanoi 100000, Vietnam}
\newcommand{\AdrH}{Institute of Physics, Vietnam Academy of Science and Technology, 10 Dao Tan, Giang Vo, Hanoi 100000, Vietnam}

\title{Unifying flavor hierarchies, neutrino masses, and dark matter}

\author{N. T. Duy}
\email{ntduy@iop.vast.vn}
\affiliation{\AdrH}
\author{A. E. C\'arcamo Hern\'andez}
\email{antonio.carcamo@usm.cl}
\affiliation{{Universidad T\'ecnica Federico Santa Mar\'{\i}a, Casilla 110-V, Valpara\'{\i}so, Chile}}
\affiliation{{Centro Cient\'{\i}fico-Tecnol\'ogico de Valpara\'{\i}so, Casilla 110-V, Valpara\'{\i}so, Chile}}
\affiliation{{Millennium Institute for Subatomic Physics at High-Energy Frontier
(SAPHIR), Fern\'andez Concha 700, Santiago, Chile}}
\author{D. T. Binh}
\email{dinhthanhbinh@tdtu.edu.vn}
\affiliation{Laboratory of Advanced Materials and Natural Resources, Institute for
Advanced Study in Technology, Ton Duc Thang University, Ho Chi Minh City, Vietnam}
\affiliation{Faculty of Applied Sciences, Ton Duc Thang University, Ho Chi Minh City, Vietnam}
\author{Do Thi Ha}
\email{hak37sp2spl@gmail.com}
\affiliation{Tran Quoc Tuan University - First Army Academy, Doai Phuong, Hanoi 100000, Vietnam}
\author{Duong Van Loi}
\email{loi.duongvan@phenikaa-uni.edu.vn (corresponding author)}
\affiliation{\AdrHEPC}

\date{\today}

\begin{abstract}
We propose a unified framework in which flavor hierarchies, neutrino masses, and dark matter are intrinsically connected through the hypercharge splitting $U(1)_Y\to U(1)_\mathcal{Y}\times U(1)_R$ and an additional dark gauge symmetry $U(1)_D$. The anomaly-free family-dependent gauge charges give rise to a hierarchical pattern of vacuum expectation values, accounting for the observed mass hierarchies of Standard Model charged fermions without invoking strongly hierarchical Yukawa couplings. The same gauge structure naturally realizes a hybrid type-I seesaw and scotogenic mechanisms for neutrino mass generation, while yielding a residual symmetry that stabilizes a Majorana dark matter candidate and ensures the radiative origin of the scotogenic contribution to the active neutrino mass matrix. We investigate the phenomenological implications for electroweak precision observables, flavor-changing neutral currents, heavy neutral gauge boson production, and dark matter. Viable dark matter solutions consistent with the observed relic abundance and direct detection constraints are found in the multi-TeV mass regime. Remarkably, the underlying gauge structure ensures an exact cancellation of the tree-level gauge-mediated dark matter--nucleon scattering amplitude at zero momentum transfer, whereas the scalar-mediated spin-independent scattering cross section, although suppressed, can approach current experimental limits.
\end{abstract}

\maketitle

\section{Introduction}
Despite its tremendous experimental success, the Standard Model (SM) of particle physics leaves several fundamental questions unanswered, including the origin of fermion mass hierarchies, the smallness of neutrino masses, and the nature of dark matter (DM)~\cite{ParticleDataGroup:2026mpi, McDonald:2016ixn, Kajita:2016cak, Planck:2018vyg, Zwicky:1933gu, Rubin:1970zza}. The coexistence of these puzzles suggests that flavor and dark sectors may not be independent, but instead originate from a common underlying gauge symmetry beyond the SM.

The flavor puzzle has motivated numerous extensions of the SM, including Froggatt--Nielsen constructions~\cite{Froggatt:1978nt, Leurer:1992wg, Leurer:1993gy}, extra-dimensional models~\cite{Arkani-Hamed:1999ylh, Kaplan:2001ga, Grossman:1999ra, Gherghetta:2000qt}, discrete flavor symmetries~\cite{Altarelli:2010gt, Ishimori:2010au, Feruglio:2015jfa}, and radiative scenarios~\cite{Lahanas:1982et, Barr:1979xt}. Among these possibilities, Abelian gauge extensions with generation-dependent charges provide a particularly economical and predictive framework for realizing fermion mass hierarchies~\cite{Binetruy:1994ru, Dudas:1995yu, Langacker:2008yv}. 

Neutrino oscillation experiments have firmly established that neutrinos are massive and mixed, thereby requiring physics beyond the SM. Their tiny masses can arise from seesaw mechanisms~\cite{Minkowski:1977sc,Gell-Mann:1979vob,Yanagida:1979as,Glashow:1979nm,Mohapatra:1979ia,Mohapatra:1980yp,Lazarides:1980nt,Schechter:1980gr,Schechter:1981cv}, radiative (scotogenic) models~\cite{Zee:1980ai,Zee:1985id,Babu:1988ki,Krauss:2002px,Ma:2006km}, or hybrid realizations~\cite{Kubo:2006rm,Rojas:2018wym,Barreiros:2020gxu,Mandal:2021yph,Ganguly:2022qxj,Kumar:2023moh,VanDong:2023xbd,VanLoi:2024ptt}. In parallel, astrophysical and cosmological observations provide compelling evidence for DM, whose stability is often ensured by a discrete or residual symmetry~\cite{Jungman:1995df, Bertone:2004pz, Krauss:1988zc, Preskill:1990bm}.

From a gauge-theoretic perspective, it is natural to consider extensions of the SM that distinguish not only between fermion chiralities but also among different generations~\cite{Kanemura:2013qva, Nomura:2017ezy, VanLoi:2026vqn}. Since right-handed fermions are singlets under the SM weak interactions, they provide a minimal and relatively unconstrained sector for additional gauge dynamics. On the other hand, the observed feebleness of non-gravitational DM interactions suggests that the SM fields may remain neutral under a dark symmetry~\cite{Ma:2013yga, Lindner:2013awa, Alexander:2016aln, Battaglieri:2017aum, VanDong:2024lry}. These considerations motivate a unified framework in which flavor structure, neutrino masses, and DM stability originate from the right-handed sector.

In this work, we construct a flavored $U(1)_\mathcal{Y} \times U(1)_R \times U(1)_D$ extension of the SM. The $U(1)_D$ factor, interpreted as a dark gauge symmetry, acts only on right-handed neutrinos among the fermions, with anomaly cancellation yielding the nonuniversal charge pattern $(d,-d,0)$. The $U(1)_R$ factor, arising from the hypercharge splitting $U(1)_Y \to U(1)_\mathcal{Y} \times U(1)_R$, extends the same family-dependent charge structure to all other right-handed fermions. In this way, the nonuniversal right-handed gauge symmetry is naturally embedded into the hypercharge sector rather than introduced as an independent Abelian factor. Consequently, the flavor structure is inherited from this nonuniversal charge pattern, while right-handed fermions simultaneously acquire new gauge interactions, thereby opening a genuine gauge portal between the dark and visible sectors. This gauge portal distinguishes the present framework from standard scotogenic models and related constructions, where the dark sector typically communicates with the SM only through scalar or Yukawa interactions~\cite{Ma:2006km,VanDong:2023xbd,VanLoi:2024ptt,VanLoi:2025fmy}.

A central consequence of this setup is a unified symmetry-driven origin of the charged-fermion mass hierarchy, neutrino masses, and DM stability. The scalar sector contains three Higgs doublets that are even under the residual symmetry left after the breaking of $U(1)_D$. Only one of these three doublets acquires a tree-level vacuum expectation value (VEV), which is responsible for the masses of the third-generation charged fermions, while the remaining doublets develop loop-induced VEVs after the breaking of $U(1)_\mathcal{Y} \times U(1)_R$, accounting for the masses of the lighter charged-fermion generations. In addition, two inert Higgs doublets, which are odd under the same residual symmetry, are introduced to participate in the radiative generation of the induced VEVs while simultaneously contributing to neutrino mass generation through the scotogenic mechanism. The residual symmetry of $U(1)_D$ governs these radiative effects and also ensures the stability of the DM candidate. Thus, this residual symmetry provides a common organizing principle for the charged-fermion mass hierarchy, neutrino mass generation, and DM stability. The underlying gauge structure also has a remarkable phenomenological consequence: the tree-level gauge-mediated DM--nucleon scattering amplitudes cancel exactly at zero momentum transfer, while the scalar-mediated spin-independent cross section, although suppressed, can lie close to current experimental limits.

The paper is organized as follows. In Sec.~\ref{model}, we introduce the model, describing its particle content, symmetry-breaking pattern, gauge and scalar spectra, and fermion–gauge boson interactions. In Sec.~\ref{fermionmass}, we discuss the masses and mixings of charged fermions and active neutrinos. Constraints from electroweak precision tests and flavor physics, together with heavy neutral gauge boson production at hadron colliders, are examined in Sec.~\ref{constraint}. DM phenomenology is analyzed in Sec.~\ref{darkmatter}, and our conclusions are drawn in Sec.~\ref{conclusion}.

\section{\label{model}The $U(1)_\mathcal{Y} \times U(1)_R \times U(1)_D$ framework}
\subsection{Gauge structure, anomaly cancellation, and fermion content}
We first introduce a dark gauge symmetry $U(1)_D$, under which only right-handed neutrinos among the fermions are charged. Their dark charges are parametrized as $D=k_a d$, with $d\neq0$, where $a=1,2,3$ labels the fermion generations and $k_a$ denotes generation-dependent coefficients. The cancellation of the mixed gravitational and cubic $U(1)_D$ anomalies requires
\bea k_1+k_2+k_3&=&0,\hs k_1^3+k_2^3+k_3^3=0.\label{anomaly1}\eea
Using the identity $k_1^3+k_2^3+k_3^3=3k_1k_2k_3$, valid for $k_1+k_2+k_3=0$, one immediately obtains $k_1k_2k_3=0$. Up to a permutation of generations and an overall normalization, the nontrivial solution is $(k_1,k_2,k_3)=(1,-1,0)$, yielding the characteristic nonuniversal dark charge structure $(d,-d,0)$.

To extend this family-dependent charge structure to the charged fermion sector, we employ the hypercharge splitting $U(1)_Y\to U(1)_\mathcal{Y}\times U(1)_R$, as discussed in the Introduction. The corresponding charges are defined as $\mathcal{Y}=Y-k_a r_f$ and $R=k_a r_f$, where $r_f\,(f=u,d,e,\nu)$ vanish for all left-handed fermions but take nonzero, generally species-dependent values for right-handed fermions. Once Eq.~\eqref{anomaly1} is satisfied, the only remaining anomaly cancellation condition arises from the mixed Abelian anomaly involving the SM hypercharge and $U(1)_R$,
\bea r_d^2+r_e^2-2r_u^2=0.\label{anomaly2}\eea

A simple and economical solution to Eq.~\eqref{anomaly2} is $r_u=-r$, $r_d=r_e=r$, where $r\neq0$ is a common normalization parameter. The parameter $r_\nu$ remains unconstrained by anomaly cancellation and is chosen to be $r_\nu=-r/2$ to allow the renormalizable interactions responsible for scotogenic neutrino mass generation. The quantum numbers of the fermion multiplets under the full gauge symmetry,
\be SU(3)_C\times SU(2)_L\times U(1)_\mathcal{Y}\times U(1)_R\times U(1)_D,\label{gaugesymmetry}\ee
are summarized in Table~\ref{tab1}. After the spontaneous breaking of $U(1)_D$, a residual discrete symmetry survives, $P_D=(-1)^{D/d}$, under which $\nu_{1R}$ and $\nu_{2R}$ are odd, while all remaining fermions are even.

\begin{table}[t]
\bc
\begin{tabular}{lcccccccccc}
\hline\hline
Field & $SU(3)_C\otimes SU(2)_L$ & $U(1)_\mathcal{Y}$ & $U(1)_R$ & $U(1)_D$ & $P_D$\\ \hline
$q_{aL}=\begin{pmatrix}u_{aL}\\ d_{aL}\end{pmatrix}$ & $({\bf 3},{\bf 2})$ & $\fr 1 6$ & $0$ & $0$ & $+$\\
$l_{aL}=\begin{pmatrix}\nu_{aL}\\e_{aL}\end{pmatrix}$ & $({\bf 1},{\bf 2})$ & $-\fr 1 2$ & $0$ & $0$ & $+$\\
$d_{1R}$ & $({\bf 3},{\bf 1})$ & $-\fr 1 3 -r$ & $r$ & $0$ & $+$\\
$d_{2R}$ & $({\bf 3},{\bf 1})$ & $-\fr 1 3 +r$ & $-r$ & $0$ & $+$\\
$d_{3R}$ & $({\bf 3},{\bf 1})$ & $-\fr 1 3$ & $0$ & $0$ & $+$\\
$u_{1R}$ & $({\bf 3},{\bf 1})$ & $\fr 2 3 +r$ & $-r$ & $0$ & $+$\\
$u_{2R}$ & $({\bf 3},{\bf 1})$ & $\fr 2 3 -r$ & $r$ & $0$ & $+$\\
$u_{3R}$ & $({\bf 3},{\bf 1})$ & $\fr 2 3$ & $0$ & $0$ & $+$\\
$e_{1R}$ & $({\bf 1},{\bf 1})$ & $-1-r$ & $r$ & $0$ & $+$\\
$e_{2R}$ & $({\bf 1},{\bf 1})$ & $-1+r$ & $-r$ & $0$ & $+$\\
$e_{3R}$ & $({\bf 1},{\bf 1})$ & $-1$ & $0$ & $0$ & $+$\\
$\nu_{1R}$ & $({\bf 1},{\bf 1})$ & $\fr r 2$ & $-\fr r 2$ & $d$ & $-$\\
$\nu_{2R}$ & $({\bf 1},{\bf 1})$ & $-\fr r 2$ & $\fr r 2$ & $-d$ & $-$\\
$\nu_{3R}$ & $({\bf 1},{\bf 1})$ & $0$ & $0$ & $0$ & $+$\\ 
\hline\hline
\end{tabular}
\caption[]{\label{tab1}Quantum numbers of the fermion multiplets under the gauge symmetry defined in Eq.~(\ref{gaugesymmetry}). The last column shows the residual parity $P_D=(-1)^{D/d}$.}
\ec
\end{table}

\subsection{Scalar sector and symmetry breaking}
The scalar sector of the model is summarized in Table~\ref{tab2}. In order to explain the observed fermion mass hierarchies, we employ a three-Higgs-doublet framework consisting of the SM-like Higgs doublet $\phi$ and two additional doublets $\phi_1$ and $\phi_2$. The doublet $\phi$ is neutral under $U(1)_R$ and its electrically neutral component develops a tree-level VEV, $\langle\phi^0\rangle=v/\sqrt2$. In contrast, owing to their nontrivial $U(1)_R$ charges and an appropriate choice of scalar potential parameters, the doublets $\phi_1$ and $\phi_2$ acquire no VEVs at tree level. After the spontaneous breaking of $U(1)_\mathcal{Y}\times U(1)_R$, however, radiative effects induce naturally suppressed VEVs for $\phi_{1,2}$, $\langle\phi^0_{1,2}\rangle=v_{1,2}/\sqrt2$. Consequently, the small masses of the first two fermion generations are governed by the loop-induced VEVs, while the larger masses of the third generation arise at tree level. The observed flavor hierarchy is thus directly linked to the symmetry structure and radiative dynamics of the model.

\begin{table}[t]
\bc
\begin{tabular}{l|ccccccccc}
\hline\hline
Field & $SU(3)_C\otimes SU(2)_L$ & $U(1)_\mathcal{Y}$ & $U(1)_R$ & $U(1)_D$ & $P_D$ & VEV \\\hline
$\phi=\begin{pmatrix}
\phi^+\\
\phi^0\end{pmatrix}$ & $({\bf 1,2})$ & $\fr 1 2$ & $0$ & $0$ & $+$ & $\fr{v}{\sqrt2}$\\
$\phi_1=\begin{pmatrix}
\phi^+_1\\
\phi^0_1\end{pmatrix}$ & $({\bf 1,2})$ & $\fr 1 2+r$ & $-r$ & $0$ & $+$ & $\fr{v_1}{\sqrt2}$\\
$\phi_2=\begin{pmatrix}
\phi^+_2\\
\phi^0_2\end{pmatrix}$ & $({\bf 1,2})$ & $\fr 1 2-r$ & $r$ & $0$ & $+$ & $\fr{v_2}{\sqrt2}$\\
$\chi_1$ & $({\bf 1,1})$ & $r$ & $-r$ & $2d$ & $+$ & $\frac{\La_1}{\sqrt2}$\\
$\chi_2$ & $({\bf 1,1})$ & $\fr{r}{3}$ & $-\fr{r}{3}$ & $0$ & $+$ & $\frac{\La_2}{\sqrt2}$\\
$\eta_1=\begin{pmatrix}
\eta^+_1\\
\eta^0_1\end{pmatrix}$ & $({\bf 1,2})$ & $\fr 1 2+\fr r 2$ & $-\fr r 2$ & $d$ & $-$ & $0$ \\
$\eta_2=\begin{pmatrix}
\eta^+_2\\
\eta^0_2\end{pmatrix}$ & $({\bf 1,2})$ & $\fr 1 2-\fr r 2$ & $\fr r 2$ & $-d$ & $-$ & $0$\\
$\rho_1$ & $({\bf 1,1})$ & $-\fr{r}{6}$ & $\fr{r}{6}$ & $d$ & $-$ & $0$\\
$\rho_2$ & $({\bf 1,1})$ & $-\fr{r}{6}$ & $\fr{r}{6}$ & $-d$ & $-$ & $0$\\
\hline\hline
\end{tabular}
\caption[]{\label{tab2}Quantum numbers of the scalar fields under the gauge symmetry in Eq.~(\ref{gaugesymmetry}), together with their residual parity $P_D$ and vacuum expectation values.}
\ec
\end{table}

The singlet scalar $\chi_1$ carries nontrivial charges under both $U(1)_R$ and $U(1)_D$ symmetries, while $\chi_2$ is neutral under the latter. Their VEVs jointly break $U(1)_\mathcal{Y}\times U(1)_R\times U(1)_D$ down to $U(1)_Y\times P_D$, where $P_D=(-1)^{D/d}$ is the residual discrete symmetry originating from $U(1)_D$. In addition to their roles in symmetry breaking, the VEV of $\chi_1$ generates Majorana masses for $\nu_{1R}$ and $\nu_{2R}$, whereas that of $\chi_2$ is essential for the radiative generation of $v_{1,2}$. Under $P_D$, all SM fermions, $\nu_{3R}$, $\phi$, $\phi_{1,2}$, and $\chi_{1,2}$ are even, whereas $\nu_{1,2R}$ are odd.

\begin{figure}[t]
\centering
\includegraphics[scale=1]{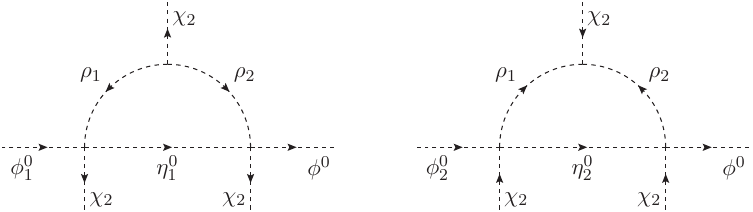}
\caption[]{\label{PlotVEVs}Feynman diagrams responsible for generating $v_1$ and $v_2$ VEVs.}
\end{figure}

The tree-level Yukawa interaction $\bar{l}_{aL}\tilde{\phi}\nu_{3R}$ gives rise to a rank-one active neutrino mass matrix through the type-I seesaw mechanism, which alone cannot account for the observed neutrino oscillation data~\cite{ParticleDataGroup:2026mpi, McDonald:2016ixn, Kajita:2016cak}. We therefore introduce two inert scalar doublets $\eta_1$ and $\eta_2$ to generate additional neutrino masses through scotogenic loops involving $\nu_{1,2R}$, as illustrated in Fig.~\ref{Plotneumass} (see Sec.~\ref{fermionmass}). These doublets, together with two $P_D$-odd scalar singlets $\rho_1$ and $\rho_2$, also mediate the loop-induced VEVs of $\phi_1$ and $\phi_2$, as shown in Fig.~\ref{PlotVEVs}. The same dark sector thus provides a common origin for the radiative contributions to neutrino masses and flavor hierarchies, while the residual symmetry ensures the stability of the lightest $P_D$-odd particle.

The most general renormalizable scalar potential invariant under the gauge symmetry in Eq.~(\ref{gaugesymmetry}) and the residual parity $P_D$ can be written as $V = V_{\rm even} + V_{\rm odd} + V_{\rm mix}$, where the three parts correspond to the $P_D$-even sector, the $P_D$-odd (inert) 
sector, and their interactions. The $P_D$-even part involves the fields $\phi$, $\phi_{1,2}$, and $\chi_{1,2}$,
\bea
V_{\rm even} &=& \mu_0^2\, \phi^\dagger \phi + \mu_1^2\, \phi_1^\dagger \phi_1 + \mu_2^2\, \phi_2^\dagger \phi_2 + \mu_3^2\, \chi_1^* \chi_1 + \mu_4^2\, \chi_2^* \chi_2+ \la_0 (\phi^\dagger \phi)^2 + \la_1 (\phi_1^\dagger \phi_1)^2 + \la_2 (\phi_2^\dagger \phi_2)^2 \crn
&& + \la_3 (\chi_1^* \chi_1)^2 + \la_4 (\chi_2^* \chi_2)^2 + (\phi^\dagger \phi)(\la_5 \phi_1^\dagger \phi_1+ \la_6 \phi_2^\dagger \phi_2+ \la_7 \chi_1^* \chi_1+ \la_8 \chi_2^* \chi_2)\crn
&&+ \la_9 (\phi^\dagger \phi_1)(\phi_1^\dagger \phi)+ \la_{10} (\phi^\dagger \phi_2)(\phi_2^\dagger \phi)+ (\phi_1^\dagger \phi_1)(\la_{11}\phi_2^\dagger \phi_2+ \la_{12}\chi_1^* \chi_1+ \la_{13} \chi_2^* \chi_2)\crn
&&+ \la_{14} (\phi_1^\dagger \phi_2)(\phi_2^\dagger \phi_1)+ (\phi_2^\dagger \phi_2)(\la_{15}\chi_1^* \chi_1+ \la_{16}\chi_2^* \chi_2)+ \la_{17}(\chi_1^* \chi_1)(\chi_2^* \chi_2)\crn
&&+[\la_{18}(\phi^\dagger \phi_1)(\phi^\dagger \phi_2)+ \text{H.c.}].
\eea
The $P_D$-odd (inert) sector contains $\eta_{1,2}$ and $\rho_{1,2}$,
\bea
V_{\rm odd} &=& \mu_5^2\, \eta_1^\dagger \eta_1 + \mu_6^2\, \eta_2^\dagger \eta_2 
+ \mu_7^2\, \rho_1^* \rho_1 + \mu_8^2\, \rho_2^* \rho_2 + \la_{19} (\eta_1^\dagger \eta_1)^2 + \la_{20} (\eta_2^\dagger \eta_2)^2  \crn
&&+ \la_{21} (\rho_1^* \rho_1)^2+ \la_{22} (\rho_2^* \rho_2)^2 + (\eta_1^\dagger \eta_1)(\la_{23}\eta_2^\dagger \eta_2+ \la_{24}\rho_1^* \rho_1+ \la_{25} \rho_2^* \rho_2)\crn
&&+ \la_{26} (\eta_1^\dagger \eta_2)(\eta_2^\dagger \eta_1)+ (\eta_2^\dagger \eta_2)(\la_{27}\rho_1^* \rho_1+ \la_{28} \rho_2^* \rho_2)+ \la_{29} (\rho_1^* \rho_1)(\rho_2^* \rho_2).
\eea
The interaction terms between the two sectors are
\bea
V_{\rm mix} &=&(\phi^\dagger \phi)(\la_{30}\eta_1^\dagger \eta_1+\la_{31}\eta_2^\dagger \eta_2+\la_{32} \rho_1^* \rho_1+\la_{33} \rho_2^* \rho_2)+\la_{34} (\phi^\dagger \eta_1)(\eta_1^\dagger\phi)+\la_{35} (\phi^\dagger \eta_2)(\eta_2^\dagger\phi)\crn
&&+ (\phi_1^\dagger \phi_1)(\la_{36}\eta_1^\dagger \eta_1+\la_{37} \eta_2^\dagger \eta_2+\la_{38} \rho_1^* \rho_1+\la_{39} \rho_2^* \rho_2)+\la_{40}(\phi_1^\dagger \eta_1)(\eta_1^\dagger\phi_1)+\la_{41} (\phi_1^\dagger \eta_2)(\eta_2^\dagger\phi_1)\crn
&&+(\phi_2^\dagger \phi_2)(\la_{42}\eta_1^\dagger \eta_1+\la_{43} \eta_2^\dagger \eta_2+\la_{44}\rho_1^* \rho_1+\la_{45} \rho_2^* \rho_2)+\la_{46} (\phi_2^\dagger \eta_1)(\eta_1^\dagger\phi_2)\crn
&&+\la_{47} (\phi_2^\dagger \eta_2)(\eta_2^\dagger\phi_2)+(\chi_1^* \chi_1)(\la_{48} \eta_1^\dagger \eta_1+\la_{49} \eta_2^\dagger \eta_2+\la_{50} \rho_1^* \rho_1+\la_{51} \rho_2^* \rho_2)\crn
&&+(\chi_2^* \chi_2)(\la_{52} \eta_1^\dagger \eta_1+\la_{53} \eta_2^\dagger \eta_2+\la_{54} \rho_1^* \rho_1+\la_{55} \rho_2^* \rho_2)+[\mu(\eta_1^\dag\eta_2)\chi_1+\mu'\rho_1\rho_2\chi_2\crn
&&+ \la_{56}(\phi^\dagger \eta_1)\rho_2\chi_2^*+\la_{57}(\phi^\dagger \eta_2)\rho_2^*\chi_2 +\la_{58}(\phi_1^\dagger \eta_1)\rho_1^*\chi_2+\la_{59}(\phi_2^\dagger \eta_2)\rho_1\chi_2^*\crn
&&+\la_{60}(\phi_1^\dagger \eta_1)(\phi_2^\dagger \eta_2)+\la_{61}(\phi_1^\dagger \eta_2)(\phi_2^\dagger \eta_1)+\la(\phi^\dagger \eta_1)(\phi^\dagger \eta_2)+ \text{H.c.}].
\eea

Before discussing the loop-induced VEVs, let us briefly comment on the structure of the scalar potential parameters. In general, all quadratic parameters $\mu_i^2$ and quartic couplings $\la_i$ are taken to be real in order to ensure the hermiticity of the scalar potential. The dimensionful trilinear parameters $\mu$ and $\mu'$, as well as the couplings associated with non-self-conjugate operators, namely $\la_{18}$, $\la_{56-61}$, and $\la$, can in principle be complex. These phases may induce explicit CP violation in the scalar sector. In the present work, however, we do not investigate CP-violating effects and therefore assume all parameters to be real for simplicity. 

To realize the hierarchical vacuum structure of the model, we focus on the parameter region in which only the SM-like Higgs doublet $\phi$ and the singlet scalars $\chi_{1,2}$ acquire nonzero VEVs at tree level. This vacuum configuration is achieved by choosing $\mu_{0,3,4}^2<0$ and $\mu_{1,2,5,6,7,8}^2>0$, such that the scalar fields $\phi_{1,2}$, $\eta_{1,2}$, and $\rho_{1,2}$ do not develop tree-level VEVs. In addition, the quartic couplings are assumed to satisfy the bounded-from-below conditions, ensuring the stability of the scalar potential and the desired vacuum structure. Consequently, the VEVs of $\phi_{1,2}$ are generated only radiatively, while the $P_D$-odd scalar fields $\eta_{1,2}$ and $\rho_{1,2}$ remain without VEVs due to the residual symmetry.

The tree-level minimization conditions give the leading vacuum configuration,
\be
\langle\phi^0\rangle=\frac{v}{\sqrt2},\qquad 
\langle\chi_1\rangle=\frac{\La_1}{\sqrt2},\qquad
\langle\chi_2\rangle=\frac{\La_2}{\sqrt2},
\ee
with $\langle\phi_{1,2}^0\rangle = v_{1,2}/\sqrt2=0$ at tree level. After the spontaneous breaking of $U(1)_\mathcal{Y}\times U(1)_R\times U(1)_D$, however, the interactions in $V_{\rm mix}$ generate the following loop-induced effective mixing terms:
\be\mu_{01}^2\phi^\dag\phi_1+\mu_{02}^2\phi^\dag\phi_2+{\rm H.c.},\ee
where the loop-induced coefficients are given by
\bea \mu_{01}^2&=&-\frac{\la_{56}\la_{58}\mu'\La_2^3}{16\sqrt2\pi^2}\frac{m_{\rho_1}^2m_{\rho_2}^2\ln\frac{m_{\rho_1}}{m_{\rho_2}}+m_{\rho_2}^2m_{\eta_1}^2\ln\frac{m_{\rho_2}}{m_{\eta_1}}+m_{\eta_1}^2m_{\rho_1}^2\ln\frac{m_{\eta_1}}{m_{\rho_1}}}{(m_{\rho_1}^2-m_{\rho_2}^2)(m_{\rho_2}^2-m_{\eta_1}^2)(m_{\rho_1}^2-m_{\eta_1}^2)},\\
\mu_{02}^2&=&\mu_{01}^2|_{\la_{56}\to\la_{57},\la_{58}\to\la_{59},\eta_1\to\eta_2}. \eea
Here, $m_{\eta_{1,2}}$ and $m_{\rho_{1,2}}$ denote the diagonal mass parameters of the neutral inert scalars propagating in the loops. Neglecting scalar mixing and the suppressed VEVs $v_{1,2}$, their squared masses are given by
\bea
m_{\eta_1}^2 &\simeq& \frac12\left[(\la_{30}+\la_{34})v^2+\la_{48}\La_1^2+\la_{52}\La_2^2
+2\mu_5^2\right],\\
m_{\eta_2}^2 &\simeq& \frac12\left[(\la_{31}+\la_{35})v^2+\la_{49}\La_1^2+\la_{53}\La_2^2
+2\mu_6^2\right],\\
m_{\rho_1}^2 &\simeq& \frac12\left(\la_{32}v^2+\la_{50}\La_1^2+\la_{54}\La_2^2+2\mu_7^2
\right),\\
m_{\rho_2}^2 &\simeq& \frac12\left(\la_{33}v^2+\la_{51}\La_1^2+\la_{55}\La_2^2+2\mu_8^2
\right).
\eea

Assuming $\mu_{01,02}^2<0$, the induced VEVs of $\phi_{1,2}$ are obtained from the minimization conditions. In the limit $v_{1,2}\ll v$ and $|\mu_{01,02}^2|\ll \mu_{1,2}^2$, they are approximately given by
\bea
v_1 &\simeq&
-\frac{2\,\mu_{01}^2\,v}
{2\mu_1^2+(\la_5+\la_9)v^2+\la_{12}\La_1^2+\la_{13}\La_2^2},
\\
v_2 &\simeq&-\frac{2\,\mu_{02}^2\,v}
{2\mu_2^2+(\la_6+\la_{10})v^2+\la_{15}\La_1^2+\la_{16}\La_2^2}.
\eea 
The smallness of $v_{1,2}$ is therefore naturally explained by the loop suppression together with the large scalar mass scales appearing in the denominators. This mechanism provides a dynamical origin for the hierarchical fermion masses in the model.

To find mass matrices and particle spectrum in the scalar sector, we expand the neutral components around their VEVs as
\bea
\phi^0 &=&\dfrac{1}{\sqrt{2}}(v + S + i A),\hs \phi_\al^0 =\dfrac{1}{\sqrt{2}}(v_\al + S_\al + i A_\al),\\
\chi_1 &=&\dfrac{1}{\sqrt{2}}(\La_1 + S_3 + i A_3),\hs \chi_2 =\dfrac{1}{\sqrt{2}}(\La_2 + S_4 + i A_4),
\eea
where $\al=1,2$.

\medskip
\noindent
\textbf{CP-even scalars.} In the basis $(S,S_1,S_2,S_3,S_4)$, the mass-squared matrix $M_H^2$ is obtained from the scalar potential after imposing the minimization conditions. In the hierarchical limit $v_{1,2}\ll v\ll\La_{1,2}$, and assuming sufficiently small scalar mixing effects, the spectrum consists of one SM-like Higgs boson $h\simeq S$ with mass $m_h^2\simeq 2\la_0v^2-v_1\mu_{01}^2/v-v_2\mu_{02}^2/v$, and four heavy neutral scalars $H_{1,2,3,4}$ predominantly aligned with $S_{1,2,3,4}$. Neglecting the contributions proportional to $\la_{18}$ and the mixing between the singlet scalars, their masses are approximately given by
\be
m^2_{H_1}\simeq -\frac{\mu_{01}^2v}{v_1},\hs m^2_{H_2}\simeq -\frac{\mu_{02}^2v}{v_2},\hs m^2_{H_3}\simeq 2\la_3\La_1^2,\hs m^2_{H_4}\simeq 2\la_4\La_2^2.
\ee
Away from mass degeneracies and in the absence of enhanced off-diagonal mass terms, the mixing angles between the SM-like Higgs boson and the heavy states are suppressed by the VEV ratios $v_{1,2}/v$ and $v/\La_{1,2}$. While the above approximate expressions provide insight into the scalar mass spectrum in the hierarchical limit, we retain the full CP-even scalar mixing in our subsequent phenomenological analysis.\footnote{For our representative benchmark, the SM-like Higgs boson is close to the alignment limit, with its tree-level couplings to SM fermions and gauge bosons remaining close to their SM values. A dedicated analysis of Higgs signal strengths is beyond the scope of the present work.} The physical states are related to the original scalar components by $(h,H_1,H_2,H_3,H_4)^T=O^H(S,S_1,S_2,S_3,S_4)^T$, where the orthogonal mixing matrix $O^H$ is determined by numerically diagonalizing $M_H^2$ according to
\be
O^HM_H^2(O^H)^T=\mathrm{diag}(m_h^2,m_{H_1}^2,m_{H_2}^2,m_{H_3}^2,m_{H_4}^2).
\ee

\medskip
\noindent
\medskip
\noindent
\textbf{CP-odd scalars.} In the basis $(A,A_1,A_2,A_3,A_4)$, the mass-squared matrix obtained from the effective scalar potential contains two massless modes, $A_3$ and $A_4$, which, in the hierarchical limit $v_{1,2}\ll v\ll\La_{1,2}$, span the Goldstone subspace associated with the heavy neutral gauge bosons $Z'$ and $Z''$. The remaining $3\times3$ submatrix in the basis $(A,A_1,A_2)$ contains one additional massless mode,
\be
G_Z=\frac{vA+v_1A_1+v_2A_2}{v_\mathrm{EW}},
\ee
which corresponds to the Goldstone boson eaten by the SM-like $Z$ boson in this limit. Two orthonormal combinations orthogonal to $G_Z$ can be chosen as
\be
a_1=\frac{-v_2A_1+v_1A_2}{w},\hs
a_2=\frac{v(v_1A_1+v_2A_2)-w^2A}{v_\mathrm{EW}w},
\ee
where $v_\mathrm{EW}^2=v^2 + v_1^2 + v_2^2$ and $w^2=v_1^2+v_2^2$. In the basis $(G_Z,a_1,a_2)$, $G_Z$ decouples, while $a_1$ and $a_2$ mix through a $2\times2$ mass-squared matrix $M_A^2$ with elements
\bea (M^2_A)_{11}&=& -\frac{[\la_{18}v (v_1^2 - v_2^2)^2 
+ 2(\mu_{01}^2v_2^3 + \mu_{02}^2v_1^3)]v}{2 v_1 v_2 w^2},\\
(M^2_A)_{12}&=&(M^2_A)_{21}\simeq -\frac{[\la_{18}v (v_1^2 - v_2^2) - \mu_{01}^2v_2 + \mu_{02}^2v_1]v}{w^2},\\
(M^2_A)_{22}&\simeq &-\frac{(2\la_{18} v v_1 v_2 + \mu_{01}^2v_1  + \mu_{02}^2v_2)v}{w^2}.
 \eea 
Diagonalizing this submatrix, we obtain the physical states $\mathcal A_1 = c_{\varphi_A} a_1 -s_{\varphi_A} a_2$ and $\mathcal A_2 = s_{\varphi_A} a_1 +c_{\varphi_A} a_2$, where
$c_\varphi\equiv\cos\varphi$ and $s_\varphi\equiv\sin\varphi$
for any mixing angle $\varphi$. The mixing angle satisfies
\be \tan 2\varphi_A\equiv t_{2\varphi_A} = \fr{2 (M^2_A)_{12}}{(M^2_A)_{22}-(M^2_A)_{11}}\label{angle},\ee
and the corresponding mass eigenvalues are given by
\be m^2_{\mathcal{A}_{1,2}} = \fr 1 2 \left[(M^2_A)_{11}+ (M^2_A)_{22}\mp\sqrt{\left((M^2_A)_{11}-(M^2_A)_{22}\right)^2+4(M^2_A)^2_{12}}\right]\label{masses}.\ee

\medskip
\noindent
\textbf{Charged scalars.} In the basis $(\phi^\pm,\phi_1^\pm,\phi_2^\pm)$, the charged scalar sector contains one exact Goldstone mode,
\be
G_W^\pm=\frac{v\phi^\pm+v_1\phi_1^\pm+v_2\phi_2^\pm}{v_\mathrm{EW}},
\ee
which is eaten by the SM $W^\pm$ boson. Two orthonormal combinations orthogonal to $G_W^\pm$ can be chosen analogously to the CP-odd sector,
\be
h_1^\pm=\frac{-v_2\phi_1^\pm+v_1\phi_2^\pm}{w},\hs
h_2^\pm=\frac{v(v_1\phi_1^\pm+v_2\phi_2^\pm)-w^2\phi^\pm}{v_\mathrm{EW}w}.
\ee
In the basis $(G_W^\pm,h_1^\pm,h_2^\pm)$, the Goldstone mode decouples, leaving a $2\times2$ mass-squared matrix $M_C^2$ whose elements in the limit $v_{1,2}\ll v$ are approximately given by
\bea
(M_C^2)_{11}&\simeq&-\frac{[(\la_9v_2^2+\la_{10}v_1^2)v_1v_2+\la_{18}(v_1^4+v_2^4)]v^2+2(\mu_{01}^2v_2^3+\mu_{02}^2v_1^3)v}{2v_1v_2w^2},\\
(M_C^2)_{12}&=&(M_C^2)_{21}\simeq\frac{[(\la_9-\la_{10})vv_1v_2-\la_{18}v(v_1^2-v_2^2)+2(\mu_{01}^2v_2-\mu_{02}^2v_1)]v}{2w^2},\\
(M_C^2)_{22}&\simeq&-\frac{[(\la_9v_1^2+\la_{10}v_2^2+2\la_{18}v_1v_2)v+2(\mu_{01}^2v_1+\mu_{02}^2v_2)]v}{2w^2}.
\eea
Diagonalizing this submatrix yields two physical charged Higgs bosons, $H_1^\pm=c_{\varphi_C}h_1^\pm-s_{\varphi_C}h_2^\pm$ and $H_2^\pm=s_{\varphi_C}h_1^\pm+c_{\varphi_C}h_2^\pm$, with their mixing angle and masses determined analogously to Eqs.~(\ref{angle}) and (\ref{masses}).

\medskip
\noindent
\textbf{Inert sector.}
The \(P_D\)-odd scalar fields do not mix with the \(P_D\)-even sector due to the residual discrete symmetry. Consequently, the inert scalars form an independent sector consisting of charged, CP-even, and CP-odd states. In the charged sector, the fields $(\eta_1^\pm,\eta_2^\pm)$ mix through a $2\times 2$ mass matrix $\mathcal{M}^2_C$, whose entries are
\bea
(\mathcal{M}^2_C)_{11}&\simeq&\frac12\left(\la_{30}v^2+\la_{48}\La_1^2+\la_{52}\La_2^2+2\mu_{5}^2\right),\\
(\mathcal{M}^2_C)_{12}&=&(\mathcal{M}^2_C)_{21}=\dfrac{\mu \La_1}{\sqrt2},\\
(\mathcal{M}^2_C)_{22}&\simeq&\frac12\left(\la_{31}v^2+\la_{49}\La_1^2+\la_{53}\La_2^2+2\mu_{6}^2\right).
\eea
This matrix gives two physical charged inert scalars, $\mathcal H^\pm_1 = c_{\varphi_\mathcal C} \eta_1^\pm -s_{\varphi_\mathcal C} \eta_2^\pm$ and $\mathcal H^\pm_2 = s_{\varphi_\mathcal C} \eta_1^\pm +c_{\varphi_\mathcal C} \eta_2^\pm$, using a manner analogous to Eqs.~(\ref{angle}) and (\ref{masses}).

For the neutral inert sector, the singlet scalars $\rho_{1,2}$ are assumed to be approximately aligned with their physical mass eigenstates and substantially heavier than the inert doublet components $\eta_{1,2}$. Consequently, the low-energy inert dynamics is dominated by the neutral components of $\eta_{1,2}$, which are responsible for the radiative generation of active neutrino masses. Writing $\eta_\al^0=(R_\al+iI_\al)/\sqrt2$, the CP-even and CP-odd neutral scalar mass terms are approximately given by
\bea V &\supset& \fr 1 2 \begin{pmatrix} R_1 & R_2 \end{pmatrix}
\begin{pmatrix} m_{\eta_1}^2 & \frac{\sqrt{2}\mu\La_1+\la v^2}{2}\\
\frac{\sqrt{2}\mu\La_1+\la v^2}{2} & m_{\eta_2}^2 \end{pmatrix}
\begin{pmatrix} R_1 \\ R_2\end{pmatrix}\crn
&& +\fr 1 2  \begin{pmatrix} I_1 & I_2 \end{pmatrix}
\begin{pmatrix} m_{\eta_1}^2 & \frac{\sqrt{2}\mu\La_1-\la v^2}{2}\\
\frac{\sqrt{2}\mu\La_1-\la v^2}{2} &m_{\eta_2}^2 \end{pmatrix}
\begin{pmatrix} I_1 \\ I_2\end{pmatrix}. \eea 
The corresponding mixing angles are
\bea t_{2R}\simeq\fr{\sqrt{2}\mu\La_1+ \la v^2}{m_{\eta_2}^2-m_{\eta_1}^2},\hs t_{2I}\simeq\fr{\sqrt{2}\mu\La_1- \la v^2}{m_{\eta_2}^2-m_{\eta_1}^2},\label{dsmix}\eea 
leading to the mass eigenstates
\bea \mathcal{R}_1 &=& c_R R_1 -s_R R_2,\hs \mathcal{R}_2=s_R R_1 +c_R R_2,\\
\mathcal{I}_1 &=& c_I I_1 -s_I I_2,\hs \mathcal{I}_2=s_I I_1 +c_I I_2. \eea 
Their masses are given by
\bea m^2_{\mathcal{R}_{1}}&\simeq& m_{\eta_1}^2 + \fr{(\sqrt{2}\mu\La_1+\la v^2)^2}{4(m_{\eta_1}^2 - m_{\eta_2}^2)},\hs m^2_{\mathcal{R}_{2}}\simeq m_{\eta_2}^2 - \fr{(\sqrt{2}\mu\La_1+\la v^2)^2}{4(m_{\eta_1}^2 - m_{\eta_2}^2)},\label{remass}\\
m^2_{\mathcal{I}_{1}}&\simeq& m_{\eta_1}^2 + \fr{(\sqrt{2}\mu\La_1-\la v^2)^2}{4(m_{\eta_1}^2 - m_{\eta_2}^2)},\hs m^2_{\mathcal{I}_{2}}\simeq m_{\eta_2}^2 - \fr{(\sqrt{2}\mu \La_1-\la v^2)^2}{4(m_{\eta_1}^2 - m_{\eta_2}^2)}.\label{immass}\eea
The above mass expressions are obtained in the limit $v_{1,2}\ll v$ and for sufficiently small mixing, $|\sqrt{2}\mu\La_1\pm\la v^2|\ll 2|m_{\eta_1}^2-m_{\eta_2}^2|$. An important feature is the mass splitting between the CP-even and CP-odd inert scalars arising from the interplay between the $\mu$ and $\la$ interactions. In the limit $\la\to0$, the corresponding mass matrices become identical, yielding $m_{\mathcal R_\al}^2=m_{\mathcal I_\al}^2$ and identical mixing angles. Consequently, the CP-even and CP-odd contributions to the scotogenic neutrino mass matrix cancel.

\subsection{Gauge boson sector and fermion-gauge boson interactions}
Denoting the gauge fields, gauge couplings, and generators associated with the gauge symmetry in Eq.~(\ref{gaugesymmetry}) by $(G_{p\mu},A_{j\mu},\mathcal{B}_\mu,B_\mu,C_\mu)$, $(g_s,g,g_\mathcal{Y},g_R,g_D)$, and $(T_p,T_j,\mathcal{Y},R,D)$, respectively, the covariant derivative is given by\footnote{For simplicity, we neglect gauge kinetic mixing among the three Abelian gauge fields throughout this work.}
\be
D_\mu = \partial_\mu + i g_s t_p G_{p\mu} + i g T_j A_{j\mu}+ i g_\mathcal{Y} \mathcal{Y} \mathcal{B}_\mu + i g_R R B_\mu + i g_D D C_\mu,
\ee
where $p=1,2,\cdots,8$ and $j=1,2,3$. After spontaneous symmetry breaking induced by the VEVs $v, v_{1,2}, \La_{1,2}$, the gauge boson masses arise from the scalar kinetic terms $\sum_S(D^\mu S)^\dag(D_\mu S)$, where $S$ runs over the scalar multiplets $\phi$, $\phi_{1,2}$, and $\chi_{1,2}$.

\medskip
\noindent
\textbf{Charged gauge boson sector.}
The SM-like charged gauge bosons 
\be W_\mu^\pm=\frac{A_{1\mu}\mp iA_{2\mu}}{\sqrt2}\ee
are unaffected by the additional $U(1)$ symmetries and acquire the mass
\be
m_W^2 = \frac{g^2}{4}v_\mathrm{EW}^2,
\ee
which implies the relation $v_\mathrm{EW}^2\simeq 246^2\,\mathrm{GeV}^2$.

\medskip
\noindent
\textbf{Electroweak and neutral gauge boson mixing.}
The neutral gauge bosons $A_{3\mu}, \mathcal{B}_\mu, B_\mu$, and $C_\mu$ mix among themselves after spontaneous symmetry breaking through a $4\times 4$ mass-squared matrix $M^2_0$. This matrix possesses an exact zero eigenvalue corresponding to the massless photon field $A_\mu$. Defining the Weinberg angle $\theta_W$ and an additional mixing angle $\theta$ as
\be
s_W \equiv \sin\theta_W = \frac{g_\mathcal{Y} g_R}{\sqrt{g^2(g_\mathcal{Y}^2 + g_R^2) + g_\mathcal{Y}^2 g_R^2}}, \qquad
s_\theta \equiv \sin\theta = \frac{g_R}{\sqrt{g_\mathcal{Y}^2 + g_R^2}} = \frac{g_Y}{g_\mathcal{Y}},
\ee
where $g_Y$ denotes the effective hypercharge gauge coupling, the photon field $A_\mu$ and three orthonormal combinations $Z_\mu$, $Z_{1\mu}$, and $Z_{2\mu}$ are given by
\begin{align}
A_\mu &= s_W\, A_{3\mu} + c_W (s_\theta\, \mathcal{B}_\mu + c_\theta\, B_\mu), \label{eq:photon} \\
Z_\mu &= c_W\, A_{3\mu} - s_W (s_\theta\, \mathcal{B}_\mu + c_\theta\, B_\mu), \label{eq:Zboson} \\
Z_{1\mu} &= c_\theta\, \mathcal{B}_\mu - s_\theta\, B_\mu, \hs Z_{2\mu} = C_\mu. \label{eq:Zprime}
\end{align}
In the basis $(A_\mu,Z_\mu,Z_{1\mu},Z_{2\mu})$, the photon decouples exactly. Neglecting the suppressed VEVs $v_{1,2}$, the remaining neutral gauge bosons mix through the reduced $3\times3$ mass-squared matrix
\be \mathcal M^2_0\simeq \begin{pmatrix}
\frac{g^2 v^2}{4 c^2_W}&-\frac{g^2 v^2 t_W}{4c_Wt_\theta}&0\\
-\frac{g^2 v^2 t_W}{4c_Wt_\theta}&\frac{g^2 r^2 (9\La_1^2+\La_2^2)t^2_W}{9s^2_\theta c^2_\theta}& \fr{2 d g g_D r \La_1^2 t_W}{s_\theta c_\theta}\\
0&\fr{2 d g g_D r \La_1^2 t_W}{s_\theta c_\theta}&4 d^2 g_D^2 \La_1^2
\end{pmatrix}.\ee

Since $\La_{1,2}\gg v$, the neutral gauge boson mass matrix $\mathcal M_0^2$ exhibits a seesaw-like structure. In this regime, the light mass eigenstate $\mathcal Z_\mu\simeq Z_\mu-\epsilon_1 Z_{1\mu}-\epsilon_2 Z_{2\mu}$ decouples from the two heavy-state combinations $\mathcal Z_{1\mu}\simeq Z_{1\mu}+\epsilon_1 Z_\mu$ and $\mathcal Z_{2\mu}\simeq Z_{2\mu}+\epsilon_2 Z_\mu$ at leading order. Applying the seesaw diagonalization to $\mathcal M_0^2$, the mass of the light state is approximately
\be
m_\mathcal{Z}^2\simeq \frac{g^2v^2}{4c_W^2}\left(1-\fr{9v^2c^4_\theta}{4r^2\La_2^2}\right),
\ee
while the small mixing parameters are given by
\be \epsilon_1\simeq-\fr{9v^2c_\theta^3 s_\theta}{4r^2\La_2^2s_W}, \hs \epsilon_2\simeq \fr{9gv^2c^2_\theta}{8dg_Dr\La_2^2c_W}.\ee
The physical heavy gauge bosons are obtained by diagonalizing the lower-right $2\times2$ block of $\mathcal M_0^2$ at leading order,
\be Z'_\mu=c_\varphi\mathcal Z_{1\mu}-s_\varphi\mathcal Z_{2\mu},\hs Z''_\mu=s_\varphi\mathcal Z_{1\mu}+c_\varphi\mathcal Z_{2\mu},\ee
where the mixing angle is determined by
\be t_{2\varphi}=\frac{18drgg_D\La_1^2s_{2\theta}t_W}{9d^2g_D^2\La_1^2s_{2\theta}^2-g^2r^2(9\La_1^2+\La_2^2)t^2_W}. \ee
The corresponding masses, $m_{Z'}$ and $m_{Z''}$, are obtained analogously to Eq.~(\ref{masses}).

\medskip
\noindent
\textbf{Fermion--gauge boson interactions.} The interactions between fermions and gauge bosons arise from the kinetic terms $\mathcal{L}_\text{kin}\supset\sum_F \bar{F} i\gamma^\mu D_\mu F$, where the covariant derivative in the physical gauge boson basis is given by
\bea D_\mu &=& \pa_\mu + ig_s t_p G_{p\mu} + i gs_W Q A_\mu + i g (T_+W^+_\mu + \mathrm{H.c.})  \crn
&&+ i\left[\fr{g}{c_W}(T_3-s^2_W Q)-\epsilon_1(g_\mathcal{Y}\mathcal{Y}c_\theta-g_RRs_\theta)-\epsilon_2 g_DD\right]\mathcal{Z}_\mu \crn
&&+ i\left[\fr{g}{c_W}(T_3-s^2_W Q)(\epsilon_1c_\varphi-\epsilon_2s_\varphi)+c_\varphi(g_\mathcal{Y}\mathcal{Y}c_\theta-g_RRs_\theta)-s_\varphi g_DD\right]Z'_\mu\crn
&&+ i\left[\fr{g}{c_W}(T_3-s^2_W Q)(\epsilon_1s_\varphi+\epsilon_2c_\varphi)+s_\varphi(g_\mathcal{Y}\mathcal{Y}c_\theta-g_RRs_\theta)+c_\varphi g_DD\right]Z''_\mu.\label{eq:covariant_derivative}\eea 
The first line reproduces the standard QCD, electromagnetic, and charged-current weak interactions,
\be \mathcal{L} \supset -\fr{g_s}{2} \bar{q} \ga^\mu \la_p q G_{p\mu}-eQ(f')\bar{f}'\ga^\mu f' A_\mu - \fr{g}{\sqrt{2}} [(\bar{\nu}_{aL} \ga^\mu e_{aL} + \bar{u}_{aL}\ga^\mu d_{aL})W^+_\mu + \mathrm{H.c.}],\ee
while the remaining terms describe neutral current interactions mediated by $\mathcal Z_\mu$, $Z'_\mu$, and $Z''_\mu$. The neutral current Lagrangian can be written as
\bea \mathcal{L} &\supset& -\fr{g}{2c_W}\left[C_{\nu_L}^\mathcal{Z}\bar{\nu}_{aL}\gamma^\mu\nu_{aL} + C_{\al R}^\mathcal{Z}\bar{\nu}_{\al R}\gamma^\mu\nu_{\al R} + \bar{f}\ga^\mu\left(g^\mathcal{Z}_V(f)- g^\mathcal{Z}_A(f)\ga_5\right)f \right]\mathcal{Z}_\mu\crn
&&-\fr{g}{2c_W}\left[C_{\nu_L}^{Z'}\bar{\nu}_{aL}\gamma^\mu\nu_{aL} + C_{\al R}^{Z'}\bar{\nu}_{\al R}\gamma^\mu\nu_{\al R} + \bar{f}\ga^\mu\left(g^{Z'}_V(f)- g^{Z'}_A(f)\ga_5\right)f \right]Z'_\mu\crn
&&-\fr{g}{2c_W}\left[C_{\nu_L}^{Z''}\bar{\nu}_{aL}\gamma^\mu\nu_{aL} + C_{\al R}^{Z''}\bar{\nu}_{\al R}\gamma^\mu\nu_{\al R} + \bar{f}\ga^\mu\left(g^{Z''}_V(f)- g^{Z''}_A(f)\ga_5\right)f \right]Z''_\mu,\eea
where the corresponding couplings are given by
\bea 
C_{\nu_L}^\mathcal{Z} &=& 1 + \epsilon_1\fr{s_Wg_{\mathcal Y}}{g_R},\hs C_{1R}^\mathcal{Z} = -\epsilon_1\frac{s_Wr}{s_\theta c_\theta}-\epsilon_2\frac{2c_Wg_Dd}{g},\hs C_{2R}^\mathcal{Z} =-C_{1R}^\mathcal{Z},\\
g_V^\mathcal{Z}(f) &=& T_3(f_L)-2s_W^2Q(f)-\epsilon_1\fr{s_W}{g_\mathcal{Y}g_R} \left[g^2_\mathcal{Y}\left(\mathcal{Y}(f_L)+\mathcal{Y}({f_R})\right)-g_R^2R(f_R)\right],\\
g_A^\mathcal{Z}(f) &=& T_3(f_L)-\epsilon_1\fr{s_W}{g_\mathcal{Y}g_R} \left[g^2_\mathcal{Y}\left(\mathcal{Y}(f_L)-\mathcal{Y}({f_R})\right)+g_R^2R(f_R)\right],\\
C_{\nu_L}^{Z'} &=& \epsilon_1c_\varphi-\epsilon_2s_\varphi-c_\varphi\fr{s_Wg_{\mathcal Y}}{g_R},\hs C_{1R}^{Z'} = c_\varphi\frac{s_Wr}{s_\theta c_\theta}-s_\varphi\frac{2c_Wg_Dd}{g},\hs C_{2R}^{Z'} =-C_{1R}^{Z'},\\
g_V^{Z'}(f) &=& \left(T_3(f_L)-2s_W^2Q(f)\right)(\epsilon_1c_\varphi-\epsilon_2s_\varphi)+c_\varphi\fr{s_W}{g_\mathcal{Y}g_R} \left[g^2_\mathcal{Y}\left(\mathcal{Y}(f_L)+\mathcal{Y}({f_R})\right)-g_R^2R(f_R)\right],\\
g_A^{Z'}(f) &=& T_3(f_L)(\epsilon_1c_\varphi-\epsilon_2s_\varphi)+c_\varphi\fr{s_W}{g_\mathcal{Y}g_R} \left[g^2_\mathcal{Y}\left(\mathcal{Y}(f_L)-\mathcal{Y}({f_R})\right)+g_R^2R(f_R)\right],\\
C_{\nu_L,\al R}^{Z''} &=& C_{\nu_L,\al R}^{Z'}|_{c_\varphi\to s_\varphi, s_\varphi\to -c_\varphi},\hs g_{V,A}^{Z''}(f) = g_{V,A}^{Z'}(f)|_{c_\varphi\to s_\varphi, s_\varphi\to -c_\varphi}.
\eea 
Here, $\al=1,2$, while the third right-handed neutrino $\nu_{3R}$ has no gauge interactions.

The couplings of the SM-like gauge boson $\mathcal Z_\mu$ to SM fermions receive small corrections proportional to the mixing parameter $\epsilon_1$, which is naturally suppressed by the large symmetry-breaking scale $\La_2$. In the decoupling limit $\epsilon_{1,2}\to0$, the standard electroweak neutral currents are recovered, while the couplings of $\mathcal Z_\mu$ to the right-handed neutrinos vanish. The explicit vector and axial-vector couplings of $\mathcal Z_\mu$ to charged fermions are summarized in Table~\ref{tab3}.

\begin{table}[t]
\bc
\begin{tabular}{c|cc}
\hline\hline
$f$ & $g^\mathcal{Z}_V(f)$ & $g^\mathcal{Z}_A(f)$ \\
\hline 
$e_1$ & $-\fr 1 2+2s^2_W+\epsilon_1s_W\left(\frac{r}{s_\theta c_\theta}+\frac{3g_\mathcal{Y}}{2g_R}\right)$ & $-\fr 1 2 - \epsilon_1 s_W\left(\frac{r}{s_\theta c_\theta}+\frac{g_\mathcal{Y}}{2g_R}\right)$\\
$e_2$ & $-\fr 1 2+2s^2_W-\epsilon_1s_W\left(\frac{r}{s_\theta c_\theta}-\frac{3g_\mathcal{Y}}{2g_R}\right)$ & $-\fr 1 2 + \epsilon_1 s_W\left(\frac{r}{s_\theta c_\theta}-\frac{g_\mathcal{Y}}{2g_R}\right)$\\
$e_3$ & $-\fr 1 2+2s^2_W+\epsilon_1s_W\frac{3g_\mathcal{Y}}{2g_R}$ &$-\fr 1 2 - \epsilon_1 s_W\frac{g_\mathcal{Y}}{2g_R}$\\
$u_1$ & $\fr 1 2 -\frac{4s^2_W}{3}-\epsilon_1s_W\left(\frac{r}{s_\theta c_\theta}+\frac{5g_\mathcal{Y}}{6g_R}\right)$ & $\fr 1 2 + \epsilon_1 s_W\left(\frac{r}{s_\theta c_\theta}+\frac{g_\mathcal{Y}}{2g_R}\right)$\\
$u_2$ & $\fr 1 2 -\frac{4s^2_W}{3}+\epsilon_1s_W\left(\frac{r}{s_\theta c_\theta}-\frac{5g_\mathcal{Y}}{6g_R}\right)$ & $\fr 1 2 - \epsilon_1 s_W\left(\frac{r}{s_\theta c_\theta}-\frac{g_\mathcal{Y}}{2g_R}\right)$\\
$u_3$ & $\fr 1 2 -\frac{4s^2_W}{3}-\epsilon_1s_W\frac{5g_\mathcal{Y}}{6g_R}$ & $\fr 1 2 + \epsilon_1 s_W\frac{g_\mathcal{Y}}{2g_R}$\\
$d_1$ & $-\fr 1 2 +\frac{2s^2_W}{3}+\epsilon_1s_W\left(\frac{r}{s_\theta c_\theta}+\frac{g_\mathcal{Y}}{6g_R}\right)$ & $-\fr 1 2 - \epsilon_1 s_W\left(\frac{r}{s_\theta c_\theta}+\frac{g_\mathcal{Y}}{2g_R}\right)$\\
$d_2$ & $-\fr 1 2 +\frac{2s^2_W}{3}-\epsilon_1s_W\left(\frac{r}{s_\theta c_\theta}-\frac{g_\mathcal{Y}}{6g_R}\right)$ & $-\fr 1 2 + \epsilon_1 s_W\left(\frac{r}{s_\theta c_\theta}-\frac{g_\mathcal{Y}}{2g_R}\right)$\\
$d_3$ & $-\fr 1 2 +\frac{2s^2_W}{3}+\epsilon_1s_W\frac{g_\mathcal{Y}}{6g_R}$ & $-\fr 1 2 - \epsilon_1 s_W\frac{g_\mathcal{Y}}{2g_R}$\\
\hline\hline
\end{tabular}
\caption[]{\label{tab3}Vector and axial-vector couplings of the SM-like boson $\mathcal{Z}$ to charged fermions.}
\ec
\end{table}

The heavy neutral gauge bosons $Z'$ and $Z''$ induce additional neutral current interactions associated with the extended gauge symmetry. Neglecting the small corrections proportional to $\epsilon_{1,2}$, their couplings to fermions depend on the mixing angle $\varphi$ and exhibit a nonuniversal flavor structure inherited from the family-dependent charge assignments. The corresponding vector and axial-vector couplings to charged fermions are listed in Table~\ref{tab4}. In particular, the dark right-handed neutrinos $\nu_{1,2R}$ couple to both $Z'$ and $Z''$, providing portal interactions between the visible and dark sectors.

\begin{table}[t]
\bc
\begin{tabular}{c|cccc}
\hline\hline
$f$ & $g^{Z'}_V(f)$ & $g^{Z'}_A(f)$ & $g^{Z''}_V(f)$ & $g^{Z''}_A(f)$ \\
\hline 
$e_1$ & $-c_\varphi s_W\left(\frac{r}{s_\theta c_\theta}+\frac{3g_\mathcal{Y}}{2g_R}\right)$ & $c_\varphi s_W\left(\frac{r}{s_\theta c_\theta}+\frac{g_\mathcal{Y}}{2g_R}\right)$ & $-s_\varphi s_W\left(\frac{r}{s_\theta c_\theta}+\frac{3g_\mathcal{Y}}{2g_R}\right)$ & $s_\varphi s_W\left(\frac{r}{s_\theta c_\theta}+\frac{g_\mathcal{Y}}{2g_R}\right)$ \\
$e_2$ & $c_\varphi s_W\left(\frac{r}{s_\theta c_\theta}-\frac{3g_\mathcal{Y}}{2g_R}\right)$ & $-c_\varphi s_W\left(\frac{r}{s_\theta c_\theta}-\frac{g_\mathcal{Y}}{2g_R}\right)$ & $s_\varphi s_W\left(\frac{r}{s_\theta c_\theta}-\frac{3g_\mathcal{Y}}{2g_R}\right)$ & $-s_\varphi s_W\left(\frac{r}{s_\theta c_\theta}-\frac{g_\mathcal{Y}}{2g_R}\right)$ \\
$e_3$ & $-c_\varphi s_W\frac{3g_\mathcal{Y}}{2g_R}$ & $c_\varphi s_W\frac{g_\mathcal{Y}}{2g_R}$ & $-s_\varphi s_W\frac{3g_\mathcal{Y}}{2g_R}$ & $s_\varphi s_W\frac{g_\mathcal{Y}}{2g_R}$ \\
$u_1$ & $c_\varphi s_W\left(\frac{r}{s_\theta c_\theta}+\frac{5g_\mathcal{Y}}{6g_R}\right)$ & $-c_\varphi s_W\left(\frac{r}{s_\theta c_\theta}+\frac{g_\mathcal{Y}}{2g_R}\right)$ & $s_\varphi s_W\left(\frac{r}{s_\theta c_\theta}+\frac{5g_\mathcal{Y}}{6g_R}\right)$ & $-s_\varphi s_W\left(\frac{r}{s_\theta c_\theta}+\frac{g_\mathcal{Y}}{2g_R}\right)$ \\
$u_2$ & $-c_\varphi s_W\left(\frac{r}{s_\theta c_\theta}-\frac{5g_\mathcal{Y}}{6g_R}\right)$ & $c_\varphi s_W\left(\frac{r}{s_\theta c_\theta}-\frac{g_\mathcal{Y}}{2g_R}\right)$ & $-s_\varphi s_W\left(\frac{r}{s_\theta c_\theta}-\frac{5g_\mathcal{Y}}{6g_R}\right)$ & $s_\varphi s_W\left(\frac{r}{s_\theta c_\theta}-\frac{g_\mathcal{Y}}{2g_R}\right)$ \\
$u_3$ & $c_\varphi s_W\frac{5g_\mathcal{Y}}{6g_R}$ & $-c_\varphi s_W\frac{g_\mathcal{Y}}{2g_R}$ & $s_\varphi s_W\frac{5g_\mathcal{Y}}{6g_R}$ & $-s_\varphi s_W\frac{g_\mathcal{Y}}{2g_R}$ \\
$d_1$ & $-c_\varphi s_W\left(\frac{r}{s_\theta c_\theta}+\frac{g_\mathcal{Y}}{6g_R}\right)$ & $c_\varphi s_W\left(\frac{r}{s_\theta c_\theta}+\frac{g_\mathcal{Y}}{2g_R}\right)$ & $-s_\varphi s_W\left(\frac{r}{s_\theta c_\theta}+\frac{g_\mathcal{Y}}{6g_R}\right)$ & $s_\varphi s_W\left(\frac{r}{s_\theta c_\theta}+\frac{g_\mathcal{Y}}{2g_R}\right)$ \\
$d_2$ & $c_\varphi s_W\left(\frac{r}{s_\theta c_\theta}-\frac{g_\mathcal{Y}}{6g_R}\right)$ & $-c_\varphi s_W\left(\frac{r}{s_\theta c_\theta}-\frac{g_\mathcal{Y}}{2g_R}\right)$ & $s_\varphi s_W\left(\frac{r}{s_\theta c_\theta}-\frac{g_\mathcal{Y}}{6g_R}\right)$ & $-s_\varphi s_W\left(\frac{r}{s_\theta c_\theta}-\frac{g_\mathcal{Y}}{2g_R}\right)$ \\
$d_3$ & $-c_\varphi s_W\frac{g_\mathcal{Y}}{6g_R}$ & $c_\varphi s_W\frac{g_\mathcal{Y}}{2g_R}$ & $-s_\varphi s_W\frac{g_\mathcal{Y}}{6g_R}$ & $s_\varphi s_W\frac{g_\mathcal{Y}}{2g_R}$ \\
\hline\hline
\end{tabular}
\caption[]{\label{tab4}Vector and axial-vector couplings of the new bosons $Z'$ and $Z''$ to charged fermions.}
\ec
\end{table}

\section{\label{fermionmass}Mass and mixing of fermions}
\subsection{Mass and mixing of charged fermions}
From the model particle content and symmetries the following charged fermion Yukawa interactions arise
\bea \mathcal{L} &\supset& h^d_{a1}\bar{q}_{aL}\phi_1 d_{1R} + h^d_{a2}\bar{q}_{aL}\phi_2 d_{2R} + h^d_{a3}\bar{q}_{aL}\phi d_{3R} \crn
&& + h^u_{a1}\bar{q}_{aL}\tilde{\phi}_1 u_{1R}+ h^u_{a2}\bar{q}_{aL}\tilde{\phi}_2 u_{2R} + h^u_{a3}\bar{q}_{aL}\tilde{\phi} u_{3R} \crn
&& + h^e_{a1}\bar{l}_{aL}\phi_1 e_{1R} + h^e_{a2}\bar{l}_{aL}\phi_2 e_{2R} + h^e_{a3}\bar{l}_{aL}\phi e_{3R}+\mathrm{H.c.},\label{Lyukawa}
\eea
where $a=1,2,3$ and $\tilde{\phi}_{(\al)}=i\sigma_2\phi^\ast_{(\al)}$ for $\al=1,2$. After spontaneous symmetry breaking, the charged fermion mass matrices take the common texture
\be M = -\frac{1}{\sqrt2}\begin{pmatrix}
h_{11}v_1 & h_{12}v_2 & h_{13}v\\
h_{21}v_1 & h_{22}v_2 & h_{23}v\\
h_{31}v_1 & h_{32}v_2 & h_{33}v\\
\end{pmatrix},\label{Mfermion} \ee
where $h$ collectively denotes $h^u$, $h^d$, and $h^e$ for up-type quarks, down-type quarks, and charged leptons, respectively.

To understand the hierarchical structure of charged fermion masses and flavor mixing, we introduce the Yukawa column vectors $\mathbf{h}_i=(h_{1i},h_{2i},h_{3i})^T$ with $i=1,2,3$. The Hermitian mass-squared matrix can then be expressed as
\be
M^2\equiv MM^\dagger=\fr 1 2\left(v_1^2\mathbf{h}_1\mathbf{h}_1^\dagger+v_2^2\mathbf{h}_2\mathbf{h}_2^\dagger+v^2\mathbf{h}_3\mathbf{h}_3^\dagger\right).
\ee
In the hierarchical limit $v_1\ll v_2\ll v$, assuming Yukawa vectors with comparable norms and without strong alignment, the dominant contribution to $M^2$ is $M_0^2=\fr{v^2}{2}\mathbf{h}_3\mathbf{h}_3^\dagger$, which has rank one and thus generates only the third-family fermion mass at leading order,
\be
m_3\simeq\fr{v}{\sqrt2}\|\mathbf{h}_3\|,
\ee
with the corresponding normalized eigenvector $\mathbf{n}_3=\fr{\mathbf{h}_3}{\|\mathbf{h}_3\|}$. The masses and mixing of the lighter fermions can be obtained by successively projecting the remaining Yukawa vectors onto the subspaces orthogonal to the heavier eigenstates. In particular, defining $\mathbf{h}_{2\perp}=(\mathbb{I}_3-\mathbf{n}_3\mathbf{n}_3^\dagger)\mathbf{h}_2$, we obtain the second-family fermion mass and its corresponding normalized eigenvector at leading order as
\be
m_2\simeq\fr{v_2}{\sqrt2}\|\mathbf{h}_{2\perp}\|,\hs
\mathbf{n}_2=\fr{\mathbf{h}_{2\perp}}{\|\mathbf{h}_{2\perp}\|}.
\ee
Similarly, projecting $\mathbf{h}_1$ onto the subspace orthogonal to both $\mathbf{n}_3$ and $\mathbf{n}_2$ yields $\mathbf{h}_{1\perp}=(\mathbb{I}_3-\mathbf{n}_3\mathbf{n}_3^\dagger-\mathbf{n}_2\mathbf{n}_2^\dagger)\mathbf{h}_1$.
The first-family fermion mass and its corresponding normalized eigenvector are then approximately given by
\be
m_1\simeq\fr{v_1}{\sqrt2}\|\mathbf{h}_{1\perp}\|,\hs
\mathbf{n}_1=\fr{\mathbf{h}_{1\perp}}{\|\mathbf{h}_{1\perp}\|}.
\ee
For linearly independent Yukawa vectors, the three normalized vectors $\mathbf{n}_{1,2,3}$ form an orthonormal basis, and the left-handed fermion mixing matrix is approximately given by $V_L\simeq(\mathbf{n}_1,\mathbf{n}_2,\mathbf{n}_3)$,
where the vectors $\mathbf{n}_{1,2,3}$ constitute its columns. For each charged fermion sector, the gauge and mass eigenstates are related through
\be
(u_1~u_2~u_3)_L^T=V_L^u(u~c~t)_L^T,\hs
(d_1~d_2~d_3)_L^T=V_L^d(d~s~b)_L^T,\hs
(e_1~e_2~e_3)_L^T=V_L^e(e~\mu~\tau)_L^T.
\ee
The Cabibbo--Kobayashi--Maskawa (CKM) matrix is then given by $V_{\rm CKM}=(V_L^u)^\dagger V_L^d$.

The above mass expressions imply $m_1:m_2:m_3\sim v_1:v_2:v$. The hierarchical vacuum structure thus provides a natural origin for the charged fermion mass hierarchies, with the third-family masses arising from the tree-level VEV $v$ and the lighter fermion masses governed by the radiatively induced VEVs $v_{1,2}$. Meanwhile, the relative alignment of the Yukawa vectors in the up- and down-quark sectors determines the CKM mixing pattern.

In what follows, we show that our model can successfully reproduce the following experimental values of the quark masses \cite{Xing:2020ijf}, and the CKM parameters \cite{ParticleDataGroup:2026mpi}: 
\begin{eqnarray}
m_{u}&=&1.24(22)~\text{MeV},\hs m_{d}=2.69(19)~\text{MeV} ,\hs m_{s}=53.5(4.6)~\text{MeV},  \notag \\
m_{c}&=&0.62(2)~\text{GeV} ,\hs m_{b}=2.86(3)~\text{GeV} ,\hs m_{t}=172.9(4)~\text{GeV}, \notag \\
\sin \theta _{12}&=&0.22517(68),\hs \sin \theta
_{23}=0.04189^{+0.00081}_{-0.00069},\hs \sin \theta _{13}=0.003763^{+0.000088}_{-0.000083} , \notag \\
J &=& \left(3.16^{+0.13}_{-0.11}\right)\times 10^{-5}\,,
\label{eq:Qsector-observables}
\end{eqnarray}%
where $J$ is the Jarlskog parameter. By numerically diagonalizing the quark mass matrices, we obtain a representative set of Yukawa couplings that successfully reproduces all the observables in Eq.~(\ref{eq:Qsector-observables}) within their $1\sigma$ experimental ranges,
\bea
h^u&=&10^{-2}\begin{pmatrix}
-9.47853-0.007283i & 5.38225+25.1197i & -60.9268-11.8946i\\
-7.21829+8.63762i & -17.0273+13.6350i & 57.9261+6.84732i\\
4.27219+8.52723i & -26.6519-8.90858i & -51.2310+9.284\times10^{-6}i
\end{pmatrix},\label{Mu}\\
h^d&=&10^{-2}\begin{pmatrix}
-17.8911-6.80873i & -0.031864+2.00803i & -1.00112-0.155359i\\
-7.63305+16.4910i & -1.75548+1.66316i & 0.933645+0.139257i\\
15.7715+23.4693i & -2.06589-0.418239i & -0.886438-0.0150035i
\end{pmatrix},\label{Md}
\eea
where the VEVs are chosen as
\be
v_1=10~\mathrm{MeV},\hs v_2=2~\mathrm{GeV}.
\ee
It is worth noting that the magnitudes of the Yukawa couplings lie approximately in the ranges $0.09$--$0.62$ and $0.009$--$0.28$ in the up- and down-quark sectors, respectively. Thus, the observed strong hierarchy of quark masses is driven predominantly by the hierarchical VEVs, not by strongly hierarchical Yukawa couplings.

\subsection{Mass and mixing of neutral fermions}
\begin{figure}[h]
\centering
\includegraphics[scale=1]{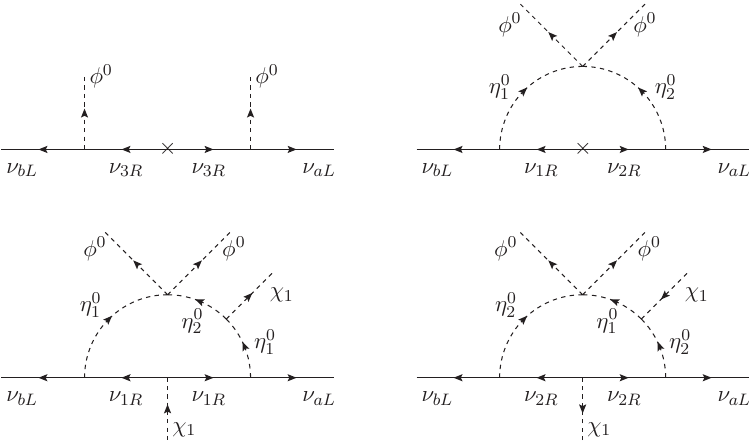}
\caption[]{\label{Plotneumass}Feynman diagrams responsible for generating neutrino masses.}
\end{figure}

The relevant Yukawa interactions involving neutral fermions are given by
\bea \mathcal{L} &\supset& h_{a1}\bar{l}_{aL}\tilde{\eta}_1\nu_{1R} + h_{a2}\bar{l}_{aL}\tilde{\eta}_2\nu_{2R} + h_{a3}\bar{l}_{aL}\tilde{\phi} \nu_{3R}\crn
&& - \fr 1 2 M_3\bar{\nu}_{3R}^c\nu_{3R} - M_{12}\bar{\nu}_{1R}^c\nu_{2R} + \fr 1 2 f_1\bar{\nu}_{1R}^c\nu_{1R}\chi_1^* + \fr 1 2 f_2\bar{\nu}_{2R}^c\nu_{2R}\chi_1 + \mathrm{H.c.}
\eea
After spontaneous symmetry breaking, neutrino masses arise from a combination of tree-level and radiative seesaw mechanisms, as indicated in Fig.~\ref{Plotneumass}.
 
\medskip
\noindent
\textbf{Seesaw contribution.} Since $\nu_{1R}$ and $\nu_{2R}$ are $P_D$-odd, only $\nu_{3R}$ couples to the SM Higgs doublet $\phi$ at the renormalizable level. In the basis $(\nu_{aL},\, \nu_{3R}^c)$ with $a=1,2,3$, the neutral fermion mass matrix is
\be
\mathcal{M}_\nu =
\begin{pmatrix}
0 & m_D \\
m_D^T & M_3
\end{pmatrix},
\ee
where $(m_D)_a=-h_{a3}v/\sqrt2$. In the limit $M_3\gg\|m_D\|$, integrating out the heavy Majorana state $\nu_{3R}$ yields the effective type-I seesaw mass matrix
\be
(m_\nu^{\text{seesaw}})_{ab}\simeq-(m_DM_3^{-1}m_D^T)_{ab}=-\frac{v^2}{2M_3}h_{a3}h_{b3},
\ee
which has rank one.

\medskip
\noindent
\textbf{Radiative (scotogenic) contribution.}
In the interaction basis, the one-loop neutrino mass arises from diagrams involving the inert scalar doublets $\eta_{1,2}$ and the $P_D$-odd right-handed neutrinos $\nu_{1,2R}$. After the breaking of $U(1)_D$, the Majorana mass matrix of $(\nu_{1R},\nu_{2R})$ is given by
\be
M_N=\begin{pmatrix}-f_1\La_1/\sqrt2 & M_{12}\\
M_{12} & -f_2\La_1/\sqrt2\end{pmatrix}.
\ee
For simplicity, we take $f_{1,2}$ and $M_{12}$ to be real and choose the parameter region in which both mass eigenvalues are positive. The matrix $M_N$ is then diagonalized by an orthogonal rotation,
\be\begin{pmatrix}N_{1R}\\N_{2R}\end{pmatrix}
=\begin{pmatrix}c_\zeta & -s_\zeta\\s_\zeta & c_\zeta\end{pmatrix}
\begin{pmatrix}\nu_{1R}\\\nu_{2R}\end{pmatrix},
\hs t_{2\zeta}=\frac{2\sqrt2 M_{12}}{(f_1-f_2)\La_1}.
\ee
The corresponding Majorana fermions are defined by $N_k=N_{kR}+N_{kR}^c$ for $k=1,2$, with masses
\be
m_{N_{1,2}}=-\frac{\Lambda_1}{2\sqrt2}(f_1+f_2)\mp\frac12\sqrt{\frac{\Lambda_1^2}{2}(f_1-f_2)^2+4M_{12}^2}.
\ee
In the DM analysis presented later, we consider the parameter region in which $N_1$ is the lightest $P_D$-odd particle and thus constitutes the DM candidate. 

Defining the effective couplings
\bea \mathcal C^a_{\mathcal R_1N_1}&=&h_{a1}c_\zeta c_R+h_{a2}s_\zeta s_R,\hs \mathcal C^a_{\mathcal R_2N_1}=h_{a1}c_\zeta s_R-h_{a2}s_\zeta c_R,\\
\mathcal C^a_{\mathcal I_1N_1}&=&h_{a1}c_\zeta c_I+h_{a2}s_\zeta s_I,\hs \mathcal C^a_{\mathcal I_2N_1}=h_{a1}c_\zeta s_I-h_{a2}s_\zeta c_I,
\eea 
while the couplings involving $N_2$ are obtained through the replacements $c_\zeta\to s_\zeta$ and $s_\zeta\to -c_\zeta$. The radiative neutrino mass matrix can be compactly written as
\be (m_\nu^{\text{rad}})_{ab}=\sum_{k=1,2}\sum_{\al=1,2}
\frac{m_{N_k}}{32\pi^2}\left[\mathcal C^a_{\mathcal R_\al N_k}\mathcal C^b_{\mathcal R_\al N_k}F(m_{N_k}^2,m_{\mathcal R_\al}^2)-
\mathcal C^a_{\mathcal I_\al N_k}\mathcal C^b_{\mathcal I_\al N_k}F(m_{N_k}^2,m_{\mathcal I_\al}^2)\right],
\ee
where $F(x,y)=y\ln(x/y)/(x-y)$. The neutrino mass vanishes when the CP-even and CP-odd inert scalars become degenerate, $m_{\mathcal R_\alpha}=m_{\mathcal I_\alpha}$,
reflecting the restoration of lepton number. Therefore, the small mass splitting between $\mathcal R_\alpha$ and $\mathcal I_\alpha$, induced by the $\lambda(\phi^\dagger\eta_1)(\phi^\dagger\eta_2)$ interaction, provides the source of lepton-number violation required for radiative neutrino mass generation.

Assuming $\La_{1,2}\sim\La\gg v$, $m_{N_k},m_{\mathcal R_\al},m_{\mathcal I_\al}\sim\La$, and $|m_{\eta_2}^2-m_{\eta_1}^2|\sim\La^2$, the differences between the CP-even and CP-odd scalar mixing angles and squared masses are of order
\be
\theta_R-\theta_I\sim\frac{\la v^2}{\La^2},\hs
m_{\mathcal R_\al}^2-m_{\mathcal I_\al}^2\sim\frac{(\mu\La_1)(\la v^2)}{\La^2}.
\ee
Both differences contribute to the radiative neutrino mass matrix. For generic Yukawa couplings and sizable heavy fermion mixing, in the absence of significant cancellations between the contributions of $N_1$ and $N_2$, the characteristic scale of the radiative neutrino masses is estimated as
\be
m_\nu^{\text{rad}}\sim\frac{h^2}{32\pi^2}\frac{\la v^2}{\La},
\ee
where $h$ denotes a typical neutrino Yukawa coupling. Therefore, the radiative neutrino masses are naturally suppressed by the loop factor, the small coupling $\la$, and the large symmetry-breaking scale $\La$. In the limit $\la\to0$, the CP-even and CP-odd inert scalar mass matrices become identical within the approximation considered here, yielding $m_{\mathcal R_\al}=m_{\mathcal I_\al}$ and $\theta_R=\theta_I$. Consequently, the corresponding contributions cancel and the radiative neutrino mass matrix vanishes.

\medskip
\noindent
\textbf{Total neutrino mass matrix.}
The full light neutrino mass matrix is given by
\be
m_\nu = m_\nu^{\text{seesaw}} + m_\nu^{\text{rad}}.
\ee
This realizes a scotoseesaw framework in which neutrino masses arise from the interplay between seesaw and radiative contributions. At tree level, the neutrino mass matrix has rank one due to the $P_D$ selection rules, yielding only one massive neutrino state. The radiative contribution can have rank two, allowing all three active neutrinos to acquire nonzero masses. Depending on the relative sizes of the seesaw and radiative contributions, either the atmospheric or the solar neutrino mass scale may originate predominantly from the loop sector. Both normal and inverted mass orderings can be accommodated for suitable choices of Yukawa couplings and model parameters.

The light neutrino mass matrix is diagonalized by a unitary matrix $U_\nu$ satisfying
\be
U_\nu^T m_\nu U_\nu=\text{diag}(m_1,m_2,m_3),
\ee
where $m_{1,2,3}$ are nonnegative. The Pontecorvo--Maki--Nakagawa--Sakata (PMNS) matrix is then given by $U_{\rm PMNS}=(V_L^e)^\dagger U_\nu$. Now we show that our model can successfully account for the following experimental values of the SM charged lepton masses, neutrino mass squared differences, leptonic mixing parameters and leptonic Dirac CP violating phase~\cite{Xing:2020ijf, Esteban:2024eli}:
\begin{eqnarray}
m_{e}&=&0.4883266(17)~\text{MeV},\hs m_{\mu }=102.87267(21)~\text{MeV},\hs m_{\tau }=1747.43(12)~\text{MeV},\notag\\
\Delta m_{21}^{2}&=&7.49(19)\times 10^{-5}~\text{eV}^{2},\hs \Delta m_{31}^{2}=\left(2.513_{-0.019}^{+0.021}\right)\times 10^{-3}~\text{eV}^{2},  \notag \\
\sin^2\theta _{12}&=&0.308_{-0.011}^{+0.012},\hs\sin^2\theta
_{23}=0.470_{-0.013}^{+0.017},\hs\sin^2\theta _{13}=0.02215^{+0.00056}_{-0.00058}\,, \notag \\
\delta_\text{CP}&=&212_{-41}^{+26}.
\label{leptonobservables}
\end{eqnarray}
By numerically diagonalizing the mass matrices of the SM charged leptons and light active neutrinos, we obtain the following representative set of parameters that reproduces the observables in Eq.~(\ref{leptonobservables}):
\be
h^e=10^{-2}\begin{pmatrix}
-3.76413+0.157227i & -3.90648-2.08588i & -0.147712+0.587120i\\
2.67902-3.33989i & -3.46016-2.25673i & 0.536540-0.132100i\\
3.80911+0.898588i & -3.73045+1.52463i & -0.580835-7.87752\times10^{-6}i
\end{pmatrix},\label{Me}
\ee and
\bea
m_\nu^{\text{seesaw}}&=&\begin{pmatrix}
6.32679+1.57919i & -6.84324+1.61043i & 3.91612+8.73021i\\
-6.84324+1.61043i & 5.76329-4.92231i & -8.06376-6.43329i\\
3.91612+8.73021i & -8.06376-6.43329i & -6.51892+12.4347i
\end{pmatrix}~\text{meV},\\
m_\nu^{\text{rad}}&=&\begin{pmatrix}
-9.36805+2.62994i & -3.55393-2.84756i & 0.226804+12.8753i\\
-3.55393-2.84756i & -3.17333-3.35179i & 4.27288+0.742445i\\
0.226804+12.8753i & 4.27288+0.742445i & 1.73178+25.3519i
\end{pmatrix}~\text{meV}.
\eea

\section{\label{constraint}Constraints}
\subsection{Electroweak precision tests}
\subsubsection{$Z$-boson mass shift}
In the present model, the SM $Z$ boson mixes at tree level with the new neutral gauge bosons $Z'$ and $Z''$, leading to a reduction in the mass of the physical SM-like gauge boson $\mathcal{Z}$ relative to the SM prediction. Given the precise experimental measurement $m_Z^{\text{exp}}=91.1879\pm0.0020$ GeV and the SM prediction $m_Z^{\text{SM}}=91.1882\pm0.0019$ GeV~\cite{ParticleDataGroup:2026mpi}, we combine the experimental and theoretical uncertainties in quadrature to obtain the following $1\sigma$ constraint on the negative mass shift:
\be
|\Delta m_{\mathcal{Z}}|<0.00306~\mathrm{GeV},
\ee
where $\Delta m_{\mathcal{Z}}\equiv m_{\mathcal{Z}}-m_Z^{\text{SM}}<0$.
\subsubsection{$\rho$ parameter}
While the mixing of the SM $Z$ boson with the new neutral gauge bosons reduces the mass of the physical $\mathcal{Z}$ boson, the $W$-boson mass remains unchanged at tree level. Consequently, the electroweak $\rho$ parameter, which is unity at tree level in the SM, receives a positive contribution from the new physics,
\be
\Delta\rho=\frac{m_W^2}{c_W^2m_\mathcal{Z}^2}-1\simeq\frac{9v^2c_\theta^4}{4r^2\La_2^2}.
\ee
Using the global fit result $\rho=1.00031\pm0.00019$~\cite{ParticleDataGroup:2026mpi}, we impose the upper bound $\Delta\rho<0.00050$, corresponding to the upper edge of the $1\sigma$ interval.
\subsubsection{$\varepsilon_{1,2}$ mixing parameters}
The mixing between the SM $Z$ boson and the additional neutral gauge bosons modifies the precisely measured vector and axial-vector couplings of the physical $\mathcal{Z}$ boson to fermions. These modifications are linear in the small mixing parameters $\varepsilon_{1,2}$ at leading order,
\be
g_{V,A}^{\mathcal{Z}}(f)=g_{V,A}^{Z}(f)+\mathcal{O}(\varepsilon_{1,2}).
\ee
As an approximate constraint motivated by electroweak precision measurements, we require $|\varepsilon_{1,2}|\lesssim10^{-3}$~\cite{ALEPH:2005ab,Erler:2009jh}.
\subsubsection{Total $\mathcal{Z}$ decay width}
An additional constraint arises from the precise measurement of the total decay width of the physical $\mathcal{Z}$ boson. The experimental value is $\Gamma_{\mathcal{Z}}^{\text{exp}}=2.4955\pm0.0023$ GeV, while the SM prediction is $\Gamma_Z^{\text{SM}}=2.4945\pm0.0006$ GeV~\cite{ParticleDataGroup:2026mpi}. Combining the experimental and theoretical uncertainties in quadrature, we obtain the following $1\sigma$ interval:
\be
-0.00138~\mathrm{GeV}<\Delta\Gamma_{\mathcal{Z}}<0.00338~\mathrm{GeV},
\ee
where $\Delta\Gamma_{\mathcal{Z}}\equiv\Gamma_{\mathcal{Z}}-\Gamma_Z^{\text{SM}}$. Neglecting the final-state fermion masses and retaining only terms linear in the shifts of the gauge couplings and the gauge boson mass, the new-physics contribution to the total decay width can be expressed as~\cite{VanLoi:2025fmy}
\bea
\Delta\Gamma_{\mathcal{Z}}&\simeq&\frac{m_Z^{\text{SM}}}{6\pi}\left(\frac{g}{2c_W}\right)^2\left\{\sum_fN_C^f\left[|G_V^Z(f)|^2\mathrm{Re}(\delta_V^f)+|G_A^Z(f)|^2\mathrm{Re}(\delta_A^f)\right]+2\sum_i|G_L^Z(\nu_{iL})|^2\mathrm{Re}(\delta^{\nu_{iL}})\right\}\crn
&&+\frac{\Delta m_{\mathcal{Z}}}{12\pi}\left(\frac{g}{2c_W}\right)^2\left\{\sum_fN_C^f\left[|G_V^Z(f)|^2+|G_A^Z(f)|^2\right]+2\sum_i|G_L^Z(\nu_{iL})|^2\right\},
\eea
where $N_C^f$ denotes the number of color degrees of freedom of the charged fermion $f$. The quantities $G_{V,A}^Z(f)$ denote the SM vector and axial-vector couplings in the fermion mass basis, while $\delta_{V,A}^f$ are their respective fractional shifts, defined by $G_{V,A}^{\mathcal{Z}}(f)=G_{V,A}^Z(f)(1+\delta_{V,A}^f)$. Similarly, $G_L^Z(\nu_{iL})$ denotes the SM coupling to the left-handed neutrino $\nu_{iL}$, and $\delta^{\nu_{iL}}$ is the corresponding fractional shift~\cite{VanLoi:2025fmy}.

\begin{figure}[t]
\centering
\includegraphics[scale=0.88]{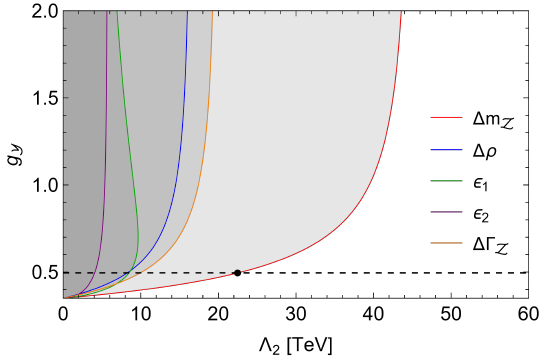}
\includegraphics[scale=0.88]{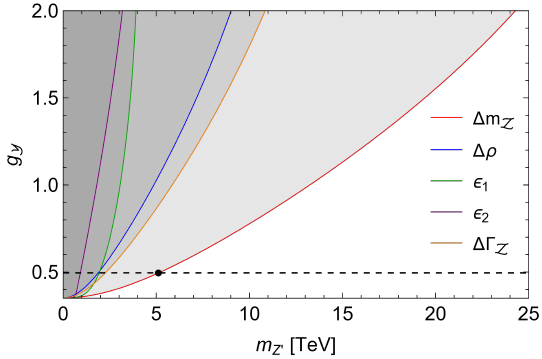}
\caption{\label{plotLa1vsg1} Electroweak precision constraints in the $(\La_2,g_\mathcal{Y})$ (left panel) and $(m_{Z'},g_\mathcal{Y})$ (right panel) planes. The red, blue, green, purple, and orange curves represent the exclusion bounds derived from the $\mathcal{Z}$-boson mass shift~\cite{ParticleDataGroup:2026mpi}, the $\rho$ parameter~\cite{ParticleDataGroup:2026mpi}, the mixing parameters $\varepsilon_1$ and $\varepsilon_2$~\cite{ALEPH:2005ab,Erler:2009jh}, and the total decay width of the $\mathcal{Z}$ boson~\cite{ParticleDataGroup:2026mpi}, respectively. The shaded regions are excluded by the corresponding electroweak precision constraints for the parameter configuration considered. The horizontal black dashed lines indicate the equal-coupling condition $g_R=g_\mathcal{Y}=\sqrt{2}g_Y$, while the black dots mark the corresponding lower bounds on $\La_2$ and $m_{Z'}$.}
\end{figure}

In Fig.~\ref{plotLa1vsg1}, we present the electroweak precision constraints in the $(\La_2,g_\mathcal{Y})$ and $(m_{Z'},g_\mathcal{Y})$ planes in the left and right panels, respectively. For this analysis, we fix $r=d=1$, $v_1=10$ MeV, and $v_2=2$ GeV. The gauge coupling $g_R$ is determined through the relation $g_R=g_\mathcal{Y}t_\theta$. The shaded regions are excluded by the corresponding electroweak precision constraints, whereas the unshaded regions satisfy all the constraints considered.

As shown in the left panel, the $\mathcal{Z}$-boson mass shift provides the most stringent lower bound on the symmetry-breaking scale $\La_2$ throughout the displayed range of $g_\mathcal{Y}$. This bound increases rapidly with $g_\mathcal{Y}$ in the small-coupling region and gradually approaches a limiting value at larger couplings, consistent with the dependence $\Delta m_\mathcal{Z}\propto c_\theta^4/\La_2^2$. A similar behavior is observed for the constraints arising from the $\rho$ parameter and the total $\mathcal{Z}$ decay width, whereas the bounds associated with the mixing parameters $\varepsilon_{1,2}$ exhibit a weaker dependence on $g_\mathcal{Y}$ in the large-coupling region.

In the right panel, the electroweak precision constraints are translated into lower bounds on the mass of the lighter new neutral gauge boson $Z'$. Unlike the behavior observed for $\La_2$, the lower bound on $m_{Z'}$ continues to increase substantially with $g_\mathcal{Y}$, owing to the dependence of the heavy gauge boson masses on both the symmetry-breaking scales and the gauge couplings. For illustration, under the equal-coupling condition $g_R=g_\mathcal{Y}=\sqrt{2}g_Y$, indicated by the horizontal black dashed lines, we obtain
\be
\La_2\gtrsim22.47~\mathrm{TeV},\hs m_{Z'}\gtrsim5.11~\mathrm{TeV},
\ee
as indicated by the black dots in the corresponding panels. These results demonstrate that electroweak precision measurements impose stringent constraints on the extended gauge sector. However, the corresponding lower bounds depend not only on $g_\mathcal{Y}$ but also on the remaining gauge coupling and symmetry-breaking scale. The exclusion boundaries displayed in Fig.~\ref{plotLa1vsg1} should therefore be understood as constraints for the particular parameter configuration considered, rather than universal lower bounds over the entire parameter space.

\subsection{Estimates of heavy gauge boson collider production rates.}
A characteristic collider signature of the model arises from the production of the additional neutral gauge bosons $Z^{\prime}$ and $Z^{\prime\prime}$ through the quark--antiquark Drell--Yan mechanism. For the benchmark scenario considered below, the $Z^{\prime\prime}$ boson is considerably heavier than the $Z^{\prime}$ boson. We therefore concentrate on the collider production of the lighter $Z^{\prime}$ boson. At leading order and within the narrow-width approximation (NWA), the inclusive production cross section of the $Z^\prime$ boson at a proton--proton collider with center-of-mass energy $\sqrt{S}$ is given by
\begin{equation}
\sigma_{pp\rightarrow Z^\prime}(S)=\frac{4\pi^2}{3m_{Z^\prime}S}\sum_{q=u,d,s,c,b}\Gamma(Z^\prime\rightarrow q\bar q)\left.\frac{d\mathcal{L}_{q\bar q}}{d\tau}\right|_{\tau=m_{Z^\prime}^2/S},
\label{eq:ZprimeProduction}
\end{equation}
where $\Gamma(Z^\prime\rightarrow q\bar q)$ denotes the corresponding partial decay width, and the quark--antiquark parton luminosity is defined as
\begin{equation}
\frac{d\mathcal{L}_{q\bar q}}{d\tau}=\int_\tau^1\frac{dx}{x}\left[f_{p/q}(x,\mu_F^2)f_{p/\bar q}\left(\frac{\tau}{x},\mu_F^2\right)+f_{p/\bar q}(x,\mu_F^2)f_{p/q}\left(\frac{\tau}{x},\mu_F^2\right)\right].
\end{equation}
Here $f_{p/q}$ and $f_{p/\bar q}$ denote the quark and antiquark parton distribution functions (PDFs), respectively, and $\mu_F$ is the factorization scale. We retain the flavor-dependent diagonal couplings of the $Z^\prime$ boson to all five quark flavors, while neglecting the contributions from flavor-changing initial states. In the numerical evaluation, we employ the CTEQ6M PDFs \cite{Pumplin:2002vw} with the factorization scale $\mu_F=\min(m_{Z^\prime},9999~\mathrm{GeV})$ to remain within the available PDF scale range.

\begin{figure}[t]
\centering
\includegraphics[scale=0.7]{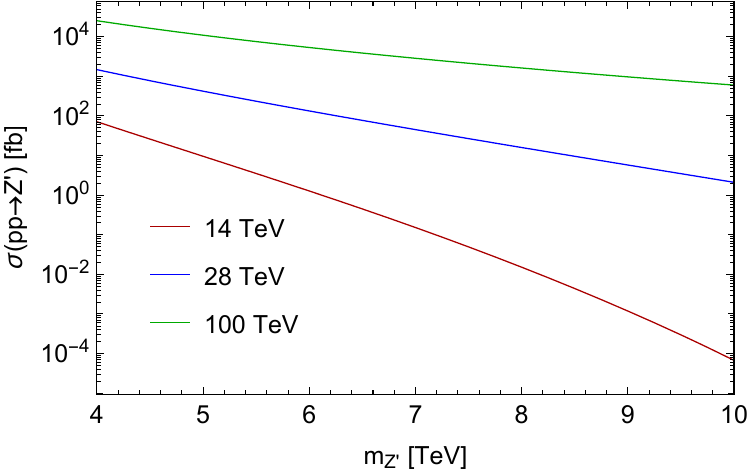}
\caption{Drell--Yan production cross section for $Z^\prime$ in the narrow-width approximation as a function of $m_{Z^\prime}$ at $\sqrt{S}=14$ TeV (red), $28$ TeV (blue), and $100$ TeV (green).}
\label{qqtoZprime}
\end{figure}

The $Z^\prime$ production cross section is shown in Fig.~\ref{qqtoZprime} for $\sqrt{S}=14$, $28$, and $100$ TeV. We adopt a benchmark scenario with $r=d=1$, $g_{\mathcal{Y}}\simeq 0.394$, $g_R\simeq 0.766$, $g_D\simeq 1.535$, $\La_1\simeq 27.67$ TeV, and $\La_2\simeq 34.83$ TeV, yielding $m_{Z^\prime}\simeq 9.62$ TeV and $m_{Z^{\prime\prime}}\simeq 88.28$ TeV. Varying $\La_2$ while keeping the remaining independent parameters fixed, we explore the mass interval $4~\mathrm{TeV}\leq m_{Z^\prime}\leq 10~\mathrm{TeV}$. All sampled points satisfy the electroweak precision constraints considered above. The resulting curves thus represent illustrative predictions along a specific parameter trajectory.

As $m_{Z^\prime}$ increases from $4$ to $10$ TeV, the production cross section decreases from approximately $71.1$ to $6.76\times 10^{-5}$ fb at $\sqrt{S}=14$ TeV, from $1467$ to $2.10$ fb at $28$ TeV, and from $2.52\times 10^4$ to $598$ fb at $100$ TeV. At the benchmark mass $m_{Z^\prime}\simeq 9.62$ TeV, the corresponding cross sections are $2.10\times 10^{-4}$, $3.08$, and $714$ fb, respectively, demonstrating the substantial enhancement of the production rates at future high-energy hadron colliders.

Existing constraints on heavy neutral gauge bosons arise from LEP I/II measurements \cite{LEP:2004xhf,Carena:2004xs} and direct searches at the LHC \cite{ATLAS:2019erb,CMS:2021ctt}, while future lepton colliders could provide complementary sensitivities \cite{Das:2021esm}. However, the corresponding mass limits depend on the specific gauge couplings and decay properties and cannot be directly translated into a universal lower bound on $m_{Z^\prime}$ in the present model.

The production of $Z^\prime$ can be probed through dijet and dilepton invariant-mass distributions, with the latter providing a particularly clean experimental signature. We therefore consider the combined dielectron and dimuon channels, whose cross section in the NWA is given by
\begin{equation}
\sigma_{pp\rightarrow Z^\prime\rightarrow\ell^+\ell^-}=\sigma_{pp\rightarrow Z^\prime}\sum_{\ell=e,\mu}\mathrm{BR}(Z^\prime\rightarrow\ell^+\ell^-).
\end{equation}
Throughout the mass interval considered, the combined dilepton branching ratio remains nearly constant at $14.60\%$.

\begin{figure}[t]
\centering
\includegraphics[scale=0.7]{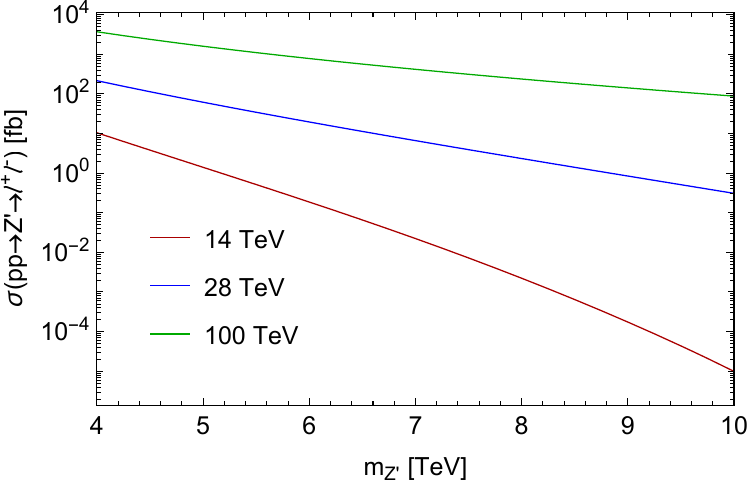}
\caption{Drell--Yan cross section for $pp\rightarrow Z^\prime\rightarrow\ell^+\ell^-$, summed over $\ell=e,\mu$, in the narrow-width approximation as a function of $m_{Z^\prime}$ at $\sqrt{S}=14$ TeV (red), $28$ TeV (blue), and $100$ TeV (green).}
\label{qqtoZprimetoll}
\end{figure}

As shown in Fig.~\ref{qqtoZprimetoll}, when $m_{Z^\prime}$ increases from $4$ to $10$ TeV, the dilepton cross section decreases from approximately $10.4$ to $9.86\times10^{-6}$ fb at $\sqrt{S}=14$ TeV, from $214$ to $0.307$ fb at $28$ TeV, and from $3.68\times10^3$ to $87.2$ fb at $100$ TeV. At the benchmark mass $m_{Z^\prime}\simeq9.62$ TeV, the corresponding cross sections are $3.07\times10^{-5}$, $0.450$, and $104$ fb, respectively. These results highlight the potential of future high-energy hadron colliders to probe the heavy $Z^\prime$ boson.

It should be noted that the total decay width satisfies $\Gamma_{Z^\prime}/m_{Z^\prime}\simeq13.14$--$13.16\%$ over the considered mass interval. Our numerical comparison with the finite-width calculation indicates that the NWA provides a reasonable estimate near the resonance at $\sqrt{S}=100$ TeV, whereas substantial deviations may arise at lower collider energies, particularly at $\sqrt{S}=14$ TeV, due to the rapidly varying parton luminosities. The results presented here should therefore be regarded as indicative production rates rather than precise predictions of the observable dilepton signal. A quantitative assessment of the experimental reach requires a dedicated collider analysis incorporating finite-width effects, interference with SM contributions, higher-order QCD corrections, detector efficiencies, and acceptance cuts, which lies beyond the scope of the present work.

\subsection{FCNCs}
Since the right-handed fermions $f_R$ ($f=u,d,e$) carry generation-dependent charges under the gauge symmetries $U(1)_{\mathcal{Y}}\times U(1)_R$, the model naturally gives rise to tree-level FCNCs, contributing to neutral meson mixing and rare decays such as $B_s\to e_I^+e_J^-$, with either $I=J$ or $I\neq J$. In particular, there are two main sources of FCNCs:

\begin{itemize}
\item Neutral gauge bosons $\mathcal{Z},Z',Z''$.

The relevant interactions responsible for gauge-mediated FCNCs are given by
\bea
\mathcal{L}^{\text{gauge boson}}_{\text{FCNC}}&\supset&\bar{f}_{1R}i\ga^\mu(ig_\mathcal{Y}\mathcal{Y}_{f_{1R}}\mathcal{B}_\mu+ig_RR_{f_{1R}}B_\mu)f_{1R}\crn
&&+\bar{f}_{2R}i\ga^\mu(ig_\mathcal{Y}\mathcal{Y}_{f_{2R}}\mathcal{B}_\mu+ig_RR_{f_{2R}}B_\mu)f_{2R}+\bar{f}_{3R}i\ga^\mu(ig_\mathcal{Y}\mathcal{Y}_{f_{3R}}\mathcal{B}_\mu)f_{3R},\label{fcnc1}
\eea
where $f=u,d,e$, and the $\mathcal{Y}$ and $R$ charges of the fermions in each generation are given in Table~\ref{tab1}. Using Eqs.~(\ref{eq:photon})--(\ref{eq:Zprime}), we express the gauge fields $\mathcal{B}_\mu$ and $B_\mu$ in terms of $A_\mu$, $Z_\mu$, and $Z_{1\mu}$ as $\mathcal{B}_\mu=s_\theta(c_WA_\mu-s_WZ_\mu)+c_\theta Z_{1\mu}$ and $B_\mu=c_\theta(c_WA_\mu-s_WZ_\mu)-s_\theta Z_{1\mu}$. Since the electromagnetic and SM neutral currents are flavor universal for fermions of the same type, only the interactions with $Z_{1\mu}$ give rise to FCNCs upon transforming the fermions to their mass eigenbasis. To account for the full mixing among the massive neutral gauge bosons, we introduce the orthogonal matrix $O^G$ defined by $(\mathcal{Z}_\mu,Z'_\mu,Z''_\mu)^T=O^G(Z_\mu,Z_{1\mu},Z_{2\mu})^T$, which diagonalizes the neutral gauge boson mass matrix $\mathcal{M}_0^2$. Consequently, we have $Z_{1\mu}=O^G_{12}\mathcal{Z}_\mu+O^G_{22}Z'_\mu+O^G_{32}Z''_\mu$. Substituting these relations into Eq.~(\ref{fcnc1}) and transforming the fermions to their mass eigenbasis, $f_{L,R}=V_{fL,R}f'_{L,R}$, we obtain the FCNC interactions mediated by the three physical neutral gauge bosons,
\be
\mathcal{L}^{\text{gauge}}_{\text{FCNC}}=\sum_{i=1}^3\bar{f}'_{IR}\ga^\mu[\Ga^{Z_i}_{fR}]_{IJ}f'_{JR}Z_{i\mu},
\ee
where $Z_i=(\mathcal{Z},Z',Z'')$, $I\neq J$, and
\be
[\Ga^{Z_i}_{fR}]_{IJ}=\fr{r_fg_\mathcal{Y}}{c_\theta}O^G_{i2}\left([V^*_{fR}]_{1I}[V_{fR}]_{1J}-[V^*_{fR}]_{2I}[V_{fR}]_{2J}\right),\label{GaIJ}
\ee
where $r_u=-r$ and $r_d=r_e=r$. In the limit of small gauge mixing, one has $O^G_{12}\simeq-\epsilon_1$, $O^G_{22}\simeq c_\varphi$, and $O^G_{32}\simeq s_\varphi$. Hence, the flavor-changing couplings of the SM-like gauge boson $\mathcal{Z}$ are suppressed by $\epsilon_1$, whereas those of $Z'$ and $Z''$ are not subject to such a suppression. Nevertheless, all three neutral gauge bosons are consistently included in our numerical analysis. Notice that the left-handed neutral gauge interactions remain flavor diagonal owing to the generation universality of the corresponding gauge charges.

\item Neutral CP-even scalars $h,H_{1,2,3,4}$ and CP-odd scalars $\mathcal{A}_{1,2}$.

Besides, the model contains additional sources of FCNCs arising from neutral scalar exchanges through the Yukawa interactions in Eq.~(\ref{Lyukawa}). Using the CP-even mixing matrix $O^H$ and the CP-odd scalar transformations obtained above, and omitting the Goldstone modes, we express the neutral components of the scalar doublets as
\bea
\phi^0&\simeq&\frac{1}{\sqrt{2}}\left[v+\sum_{k=0}^4O^H_{k1}H_k+i\frac{w}{v_\mathrm{EW}}(s_{\varphi_A}\mathcal{A}_1-c_{\varphi_A}\mathcal{A}_2)\right],\\
\phi_1^0&\simeq&\frac{1}{\sqrt{2}}\left[v_1+\sum_{k=0}^4O^H_{k2}H_k-\frac{i\mathcal{A}_1}{w}\left(v_2c_{\varphi_A}+\frac{vv_1}{v_\mathrm{EW}}s_{\varphi_A}\right)-\frac{i\mathcal{A}_2}{w}\left(v_2s_{\varphi_A}-\frac{vv_1}{v_\mathrm{EW}}c_{\varphi_A}\right)\right],\\
\phi_2^0&\simeq&\frac{1}{\sqrt{2}}\left[v_2+\sum_{k=0}^4O^H_{k3}H_k+\frac{i\mathcal{A}_1}{w}\left(v_1c_{\varphi_A}-\frac{vv_2}{v_\mathrm{EW}}s_{\varphi_A}\right)+\frac{i\mathcal{A}_2}{w}\left(v_1s_{\varphi_A}+\frac{vv_2}{v_\mathrm{EW}}c_{\varphi_A}\right)\right],
\eea
where $H_0\equiv h$, with the rows of $O^H$ indexed by $k=0,1,2,3,4$. The above expressions retain the full CP-even scalar mixing, while the CP-odd components are given in the hierarchical limit discussed above. Substituting these expressions into Eq.~(\ref{Lyukawa}) and transforming the fermions to their mass eigenbasis, we obtain the neutral scalar interactions
\be
\mathcal{L}^{\text{scalar}}=-\sum_{k=0}^4\bar{f}'_I[\Ga^{H_k}_{fR}]_{IJ}P_Rf'_JH_k-i\sum_{\al=1}^2\bar{f}'_I[\Ga^{\mathcal{A}_\al}_{fR}]_{IJ}P_Rf'_J\mathcal{A}_\al+\mathrm{H.c.},
\ee
where $P_R=\fr 1 2(1+\gamma_5)$ and $f=u,d,e$. The interactions with $I\neq J$ give rise to FCNCs. Using the diagonalization condition $V_{fL}^\dagger M_fV_{fR}=\mathrm{diag}(m_{f_1},m_{f_2},m_{f_3})$ and the mass matrix in Eq.~(\ref{Mfermion}), one obtains $-\frac{1}{\sqrt{2}}\sum_{a=1}^3[V_{fL}^*]_{aI}h^f_{a\al}=\frac{m_{f_I}}{v_\al}[V_{fR}^*]_{\al I}$, where $v_3\equiv v$. Consequently, the scalar couplings can be expressed entirely in terms of the right-handed fermion mixing matrices, fermion masses, VEVs, and scalar mixing parameters as
\bea
[\Ga^{H_k}_{fR}]_{IJ}&=&m_{f_I}\left(\frac{O^H_{k1}}{v}X^f_{3,IJ}+\frac{O^H_{k2}}{v_1}X^f_{1,IJ}+\frac{O^H_{k3}}{v_2}X^f_{2,IJ}\right),\label{GaSIJ1}\\
{}[\Ga^{\mathcal{A}_{1}}_{fR}]_{IJ}&=&\fr{r_fm_{f_I}}{rw}\left[c_{\varphi_A}\left(-\frac{v_2}{v_1}X^f_{1,IJ}+\frac{v_1}{v_2}X^f_{2,IJ}\right)-s_{\varphi_A}\left(\frac{v}{v_\mathrm{EW}}\delta_{IJ}-\frac{v_\mathrm{EW}}{v}X^f_{3,IJ}\right)\right],\label{GaSIJ2}\\
{}[\Ga^{\mathcal{A}_{2}}_{fR}]_{IJ}&=&\fr{r_fm_{f_I}}{rw}\left[s_{\varphi_A}\left(-\frac{v_2}{v_1}X^f_{1,IJ}+\frac{v_1}{v_2}X^f_{2,IJ}\right)+c_{\varphi_A}\left(\frac{v}{v_\mathrm{EW}}\delta_{IJ}-\frac{v_\mathrm{EW}}{v}X^f_{3,IJ}\right)\right],\label{GaSIJ3}
\eea
where $X^f_{a,IJ}=[V_{fR}^*]_{aI}[V_{fR}]_{aJ}$ for $a=1,2,3$. In the exact alignment limit, $(O^H_{01},O^H_{02},O^H_{03})=(v,v_1,v_2)/v_\mathrm{EW}$, the unitarity of $V_{fR}$ implies $[\Ga^h_{fR}]_{IJ}=(m_{f_I}/v_\mathrm{EW})\delta_{IJ}$. Hence, the flavor-changing couplings of the SM-like Higgs boson vanish in this limit. Away from alignment, however, all five CP-even scalars can mediate FCNCs. We consistently include their contributions, together with those of the two physical CP-odd scalars, in our numerical analysis.

\end{itemize}
	
For the $\Delta B=2$ processes responsible for $B_q$-$\bar{B}_q$ mixing ($q=d,s$), the effective Hamiltonian can be written as
\bea
\mathcal{H}^{\Delta B=2}_{\text{eff}}&=&\fr{G_F^2m_W^2(V^*_{tb}V_{tq})^2}{16\pi^2}[C^q_{\text{SM}}(\bar{b}^{\al}_{L}\ga_{\mu}q^{\al}_{L})^2+C^{q}_{RR}(\bar{b}^{\al}_{R}\ga_{\mu}q^{\al}_{R})^2+\tilde{C}^q_{LL}(\bar{b}_Rq_L)^2\crn
&&+\tilde{C}^q_{RR}(\bar{b}_Lq_R)^2+\tilde{C}^q_{LR}(\bar{b}_Rq_L)(\bar{b}_Lq_R)],\label{Heff}
\eea
where $\al$ denotes a color index. The Wilson coefficient (WC) $C^q_{\text{SM}}$ describes the SM contribution to $B_q$-$\bar{B}_q$ mixing and is given by~\cite{Buras:2012dp}
\be
C^q_{\text{SM}}=4S_0(x_t)\eta_{2B},
\ee
where $S_0(x_t)$, with $x_t=m_t^2/m_W^2$, is the Inami-Lim function~\cite{Inami:1980fz}, and $\eta_{2B}\simeq 0.84$ accounts for the next-to-leading order (NLO) QCD corrections~\cite{Buras:1990fn}.\footnote{The SM prediction for $\Delta m_K$ suffers from substantial theoretical uncertainties associated with long-distance contributions. In the present analysis, we focus on the constraints from $B_{s,d}$ meson mixing and leave a dedicated analysis of kaon mixing for future work.} Since only the right-handed fermions carry generation-dependent gauge charges, the tree-level FCNCs mediated by $\mathcal{Z},Z',Z''$ contribute exclusively to the WC $C^q_{RR}$. In contrast, the neutral scalar exchanges generate the scalar WCs $\tilde{C}^q_{LL,RR,LR}$. Using the flavor-changing couplings derived in Eqs.~(\ref{GaIJ}) and (\ref{GaSIJ1})--(\ref{GaSIJ3}), we obtain the NP WCs at the common matching scale $\mu_{\text{NP}}=\La_2$:\footnote{The model contains several distinct mediator mass scales. For simplicity, we adopt a common matching scale $\mu_{\text{NP}}=\La_2$ rather than performing successive matching at the individual mediator thresholds.}
\bea
C^{q}_{RR}&=&\fr{8\pi^2}{G_F^2m_W^2(V^*_{tb}V_{tq})^2}\sum_{i=1}^3\fr{([\Ga^{Z_i}_{dR}]_{3q})^2}{m_{Z_i}^2},\label{CqRRZp}\\
\tilde{C}^q_{RR}&=&\fr{-8\pi^2}{G_F^2m_W^2(V^*_{tb}V_{tq})^2}\left[\sum_{k=0}^4\fr{([\Ga^{H_k}_{dR}]_{3q})^2}{m_{H_k}^2}-\sum_{\al=1}^2\fr{([\Ga^{\mathcal{A}_\al}_{dR}]_{3q})^2}{m_{\mathcal{A}_\al}^2}\right],\\
\tilde{C}^q_{LR}&=&\fr{-16\pi^2}{G_F^2m_W^2(V^*_{tb}V_{tq})^2}\fr{m_q}{m_b}\left[\sum_{k=0}^4\fr{([\Ga^{H_k}_{dR}]_{3q})^2}{m_{H_k}^2}+\sum_{\al=1}^2\fr{([\Ga^{\mathcal{A}_\al}_{dR}]_{3q})^2}{m_{\mathcal{A}_\al}^2}\right],\\
\tilde{C}^q_{LL}&=&\fr{m_q^2}{m_b^2}\tilde{C}^q_{RR},
\eea
where $Z_i=(\mathcal{Z},Z',Z'')$ and $H_0\equiv h$. It is worth noting that the scalar couplings satisfy the relations $[\Ga^{H_k}_{dR}]^*_{q3}=\frac{m_q}{m_b}[\Ga^{H_k}_{dR}]_{3q}$ and $[\Ga^{\mathcal{A}_\al}_{dR}]^*_{q3}=\frac{m_q}{m_b}[\Ga^{\mathcal{A}_\al}_{dR}]_{3q}$. Consequently, the WC $\tilde{C}^q_{LL}$ is strongly suppressed relative to $\tilde{C}^q_{RR}$ by the small quark mass ratio $m_q^2/m_b^2$. Moreover, the CP-even and CP-odd scalar contributions enter $\tilde{C}^q_{RR}$ with opposite signs, allowing for destructive interference, whereas they enter $\tilde{C}^q_{LR}$ with the same overall sign.

Including the NP contributions, the mass difference in the $B_q$-$\bar{B}_q$ system is modified according to
\bea
\ep_{B_q}&=&\fr{\Delta m_{B_q}^{\text{SM+NP}}}{\Delta m_{B_q}^{\text{SM}}}=\left|1+\fr{M_{12}^{q,\text{NP}}}{M_{12}^{q,\text{SM}}}\right|\crn
&=&\left|1+\fr{C^{q}_{RR}}{C^q_{\text{SM}}}\eta_{B_q}^{6/23}+\fr{\tilde{C}^q_{RR}+\tilde{C}^q_{LL}}{C^q_{\text{SM}}}\left(\fr{m_{B_q}}{m_b+m_q}\right)^2\left(\fr{-5B^{(2)}_{B_q}\eta_{22}+B^{(3)}_{B_q}\eta_{32}}{12B^{(1)}_{B_q}}\right)\right.\crn
&&+\left.\fr{\tilde{C}^q_{LR}}{C^q_{\text{SM}}}\left[\fr{1}{6}+\left(\fr{m_{B_q}}{m_b+m_q}\right)^2\right]\eta_4\fr{B^{(4)}_{B_q}}{B^{(1)}_{B_q}}\right|.
\eea
Here, $M_{12}^{q,\text{SM}}$ and $M_{12}^{q,\text{NP}}$ denote the SM and NP contributions to the dispersive mixing amplitude, respectively, while $B^{(i)}_{B_q}$ are the corresponding hadronic bag parameters. The NP WCs are evaluated at the matching scale $\mu_{\text{NP}}=\La_2$, and their QCD evolution down to the hadronic scale $\mu_{B_q}=4.162$ GeV is incorporated through the leading-order (LO) renormalization group evolution (RGE) factors~\cite{Bagger:1997gg}, $\eta_{22}=0.983\,\eta_{B_q}^{-0.63}+0.017\,\eta_{B_q}^{0.717}$, $\eta_{32}=-0.064\,\eta_{B_q}^{-0.63}+0.064\,\eta_{B_q}^{0.717}$, and $\eta_4=\eta_{B_q}^{-24/23}$,
where $\eta_{B_q}=\al_s(\mu_{\text{NP}})/\al_s(\mu_{B_q})$. Notice that the interference between the SM and NP contributions, as well as among the different NP contributions, is retained at the amplitude level before taking the absolute value. In our numerical analysis, we require the predicted mass differences to satisfy the following $2\sigma$ ranges inferred from the experimental measurements and the corresponding SM predictions~\cite{VanLoi:2024ptt}:
\bea
\ep_{B_s}&=&\fr{\Delta m_{B_s}^{\text{SM+NP}}}{\Delta m_{B_s}^{\text{SM}}}\in[0.9072,1.0419],\label{Bq_const1}\\
\ep_{B_d}&=&\fr{\Delta m_{B_d}^{\text{SM+NP}}}{\Delta m_{B_d}^{\text{SM}}}\in[0.8728,1.0222].\label{Bq_const2}
\eea

For the rare decay $B_s\to\mu^+\mu^-$, the relevant part of the effective Hamiltonian governing the $b\to s\mu^+\mu^-$ transition is given by
\be
\mathcal{H}^{\Delta B=1}_{\text{eff}}=-\fr{4G_FV^*_{ts}V_{tb}}{\sqrt{2}}\big[C_{10}^{\text{SM}}\mathcal{O}_{10}+C'_{10}\mathcal{O}'_{10}+\sum_{i=S,P}(C_i\mathcal{O}_i+C'_i\mathcal{O}'_i)\big],
\ee
where the axial-vector operators are defined as
\be
\mathcal{O}_{10}=\fr{e^2}{16\pi^2}(\bar{s}\ga_\mu P_Lb)(\bar{\mu}\ga^\mu\ga_5\mu),\hs
\mathcal{O}'_{10}=\fr{e^2}{16\pi^2}(\bar{s}\ga_\mu P_Rb)(\bar{\mu}\ga^\mu\ga_5\mu),
\ee
while the scalar and pseudoscalar operators are defined by
\bea
&&\mathcal{O}_S=\fr{e^2}{16\pi^2}(\bar{s}P_Rb)(\bar{\mu}\mu),\hs \mathcal{O}'_S=\fr{e^2}{16\pi^2}(\bar{s}P_Lb)(\bar{\mu}\mu),\\
&&\mathcal{O}_P=\fr{e^2}{16\pi^2}(\bar{s}P_Rb)(\bar{\mu}\ga_5\mu),\hs \mathcal{O}'_P=\fr{e^2}{16\pi^2}(\bar{s}P_Lb)(\bar{\mu}\ga_5\mu).
\eea
As in the case of $\Delta B=2$ processes, the FCNCs mediated by the neutral gauge bosons $\mathcal{Z},Z',Z''$ arise exclusively from right-handed quark currents. Consequently, these gauge bosons contribute to $C'_{10}$ but not to $C_{10}$ at tree level. For the SM contribution, we use the numerical value $C_{10}^{\text{SM}}=-4.194$. Since the flavor-diagonal scalar couplings to charged leptons are real, as follows directly from Eqs.~(\ref{GaSIJ1})--(\ref{GaSIJ3}), the NP WCs can be expressed as
\bea
C'_{10}&=&-R_Z\sum_{i=1}^3\fr{[\Ga^{Z_i}_{dR}]_{23}G_A^{Z_i}(\mu)}{m_{Z_i}^2},\label{WCBsmmZp}\\
C_S&=&R_S\sum_{k=0}^4\fr{[\Ga^{H_k}_{dR}]_{23}[\Ga^{H_k}_{eR}]_{22}}{m_{H_k}^2},\hs C'_S=\frac{m_b}{m_s}C_S,\\
C_P&=&-R_S\sum_{\al=1}^2\fr{[\Ga^{\mathcal{A}_\al}_{dR}]_{23}[\Ga^{\mathcal{A}_\al}_{eR}]_{22}}{m_{\mathcal{A}_\al}^2},\hs C'_P=-\frac{m_b}{m_s}C_P,\label{WCBsmm}
\eea
where $Z_i=(\mathcal{Z},Z',Z'')$, $H_0\equiv h$, and the normalization factors are given by
\be
R_S=\fr{16\pi^2}{e^2}\fr{\sqrt{2}}{4G_FV^*_{ts}V_{tb}},\hs R_Z=\frac{g}{2c_W}R_S.
\ee
Here, $G_A^{Z_i}(\mu)$ denotes the axial-vector coupling of the neutral gauge boson $Z_i$ to the muon in the charged-lepton mass basis, as defined in the analysis of electroweak precision constraints. The above expressions include the contributions from all three massive neutral gauge bosons, five CP-even scalars, and two physical CP-odd scalars.

The ratio of the time-integrated branching fractions for the rare decay $B_s\to\mu^+\mu^-$ is given by
\be
\ep_{B_s\to\mu^+\mu^-}=\fr{\mathrm{BR}(B_s\to\mu^+\mu^-)_{\text{SM+NP}}}{\mathrm{BR}(B_s\to\mu^+\mu^-)_{\text{SM}}}=\fr{1+\mathcal{A}_{\Delta\Ga}y_s}{1+y_s}\fr{|P|^2+|S|^2}{|C^\mathrm{SM}_{10}|^2},
\ee
where $y_s=\Delta\Ga_s/(2\Ga_s)$ and
\bea
P&=&C^{\text{SM}}_{10}-C'_{10}+\fr{m_{B_s}^2}{2m_\mu m_s}C_P,\\
S&=&-\sqrt{1-\fr{4m_\mu^2}{m_{B_s}^2}}\fr{m_{B_s}^2}{2m_\mu m_s}\fr{m_b-m_s}{m_b+m_s}C_S.
\eea
The observable $\mathcal{A}_{\Delta\Ga}$ takes the value $1$ in the SM. In the presence of NP contributions, it is modified as follows~\cite{Buras:2013uqa}
\be
\mathcal{A}_{\Delta\Ga}=\fr{|P|^2\cos(2\phi_P-\phi_s^{\text{NP}})-|S|^2\cos(2\phi_S-\phi_s^{\text{NP}})}{|P|^2+|S|^2},
\ee
where $\phi_P=\arg(P/C_{10}^{\mathrm{SM}})$ and $\phi_S=\arg(S/C_{10}^{\mathrm{SM}})$. Taking into account the conjugate flavor structures of the quark currents in the $\Delta B=2$ and $\Delta B=1$ effective Hamiltonians adopted above, the NP mixing phase entering this expression is given by $\phi_s^{\mathrm{NP}}=-\arg(1+M_{12}^{s,\mathrm{NP}}/M_{12}^{s,\mathrm{SM}})$. In our numerical analysis, we take $y_s=0.0595$ and require the predicted ratio to satisfy the corresponding $2\sigma$ range,
\be
\ep_{B_s\to\mu^+\mu^-}\in[0.7574,1.0778],\label{Bsmm_const}
\ee
where the experimental branching ratio is $\mathrm{BR}(B_s\to\mu^+\mu^-)_{\text{exp}}=3.34(27)\times10^{-9}$~\cite{Czaja:2024the}, and the SM prediction, including power-enhanced QED corrections, is $\mathrm{BR}(B_s\to\mu^+\mu^-)_{\text{SM}}=3.64(12)\times10^{-9}$~\cite{ParticleDataGroup:2026mpi}.

For the numerical analysis, we fix $r=d=1$, $v_1=10$~MeV, and $v_2=2$~GeV, while independently varying the symmetry-breaking scales and gauge couplings within the ranges $0.5~\mathrm{TeV}\leq\La_1\leq40~\mathrm{TeV}$, $1~\mathrm{TeV}\leq\La_2\leq60~\mathrm{TeV}$, $0.355487\leq g_\mathcal{Y}\leq2$, and $0<g_D\leq2$,
with $g_R$ determined by the hypercharge matching condition. We impose the electroweak precision constraints and require $m_{Z'}\geq4$~TeV. For the scalar sector, we impose perturbativity, boundedness from below, positivity of the physical scalar squared masses, and local vacuum stability, while requiring $m_h=125$~GeV.

To illustrate the impact of scalar-mediated FCNCs, we compare the gauge-only and combined gauge and scalar contributions using the same $3\times10^4$ parameter configurations. The combined constraints from $B_{d,s}^0-\bar B_{d,s}^0$ mixing and $B_s\to\mu^+\mu^-$ are satisfied by 29975 configurations in the former case and 14338 configurations in the latter case, indicating significant additional restrictions from scalar-mediated FCNCs.

After imposing all these constraints, the surviving parameter configurations span the ranges $1.086~\mathrm{TeV}\lesssim\La_1\lesssim39.999~\mathrm{TeV}$, $10.096~\mathrm{TeV}\lesssim\La_2\lesssim59.997~\mathrm{TeV}$, $0.3555\lesssim g_\mathcal{Y}\lesssim1.9997$, $0.3555\lesssim g_R\lesssim1.9997$, and $0.1280\lesssim g_D\lesssim2$, with the corresponding heavy gauge boson masses lying within
$4.003~\mathrm{TeV}\lesssim m_{Z'}\lesssim34.570~\mathrm{TeV}$ and $7.095~\mathrm{TeV}\lesssim m_{Z''}\lesssim176.308~\mathrm{TeV}$, while the radiatively induced scalar mixing parameters satisfy $3.43\times10^2~\mathrm{GeV}^2\lesssim-\mu_{01}^2\lesssim5.87\times10^6~\mathrm{GeV}^2$ and $3.96\times10^2~\mathrm{GeV}^2\lesssim-\mu_{02}^2\lesssim9.60\times10^5~\mathrm{GeV}^2$. These ranges characterize the surviving numerical sample rather than absolute bounds on the model parameters.

\begin{figure}[h]
	\centering
	\includegraphics[scale=0.88]{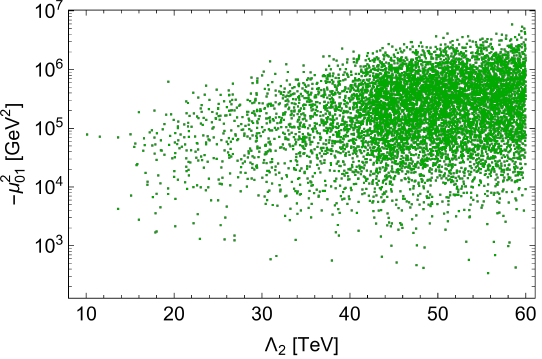}
	\includegraphics[scale=0.88]{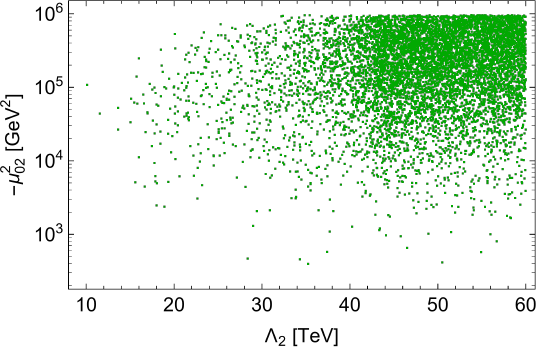}
	\caption{Surviving parameter configurations in the $(\La_2,-\mu_{01}^2)$ (left panel) and $(\La_2,-\mu_{02}^2)$ (right panel) planes, satisfying the electroweak precision and scalar-sector constraints, as well as the combined flavor constraints in Eqs.~(\ref{Bq_const1}), (\ref{Bq_const2}), and (\ref{Bsmm_const}).}
	\label{FCNC}
\end{figure}
Figure~\ref{FCNC} shows the correlations between the symmetry-breaking scale $\La_2$ and the radiatively induced scalar mixing parameters $-\mu_{01}^2$ and $-\mu_{02}^2$. Both parameters span several orders of magnitude, with larger values generally accommodated at larger $\La_2$. In particular, $-\mu_{01}^2$ exhibits a more pronounced correlation with $\La_2$, whereas $-\mu_{02}^2$ approaches an upper envelope of approximately $10^6~\mathrm{GeV}^2$. These results illustrate that sizable radiatively induced scalar mixing can remain compatible with the combined flavor constraints. The surviving configurations are more densely distributed at $\La_2\gtrsim40$~TeV, although viable solutions also exist at considerably lower symmetry-breaking scales.

\begin{figure}[h]
\centering
\includegraphics[scale=0.88]{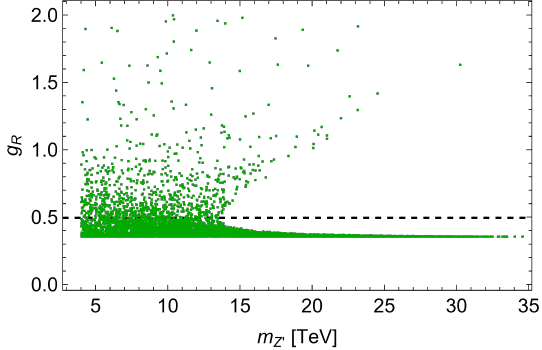}
\includegraphics[scale=0.88]{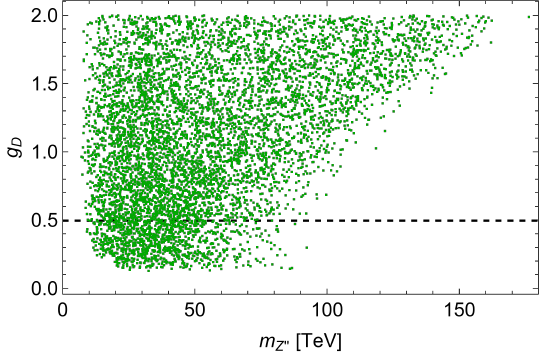}
\caption{Surviving parameter configurations in the $(m_{Z'},g_R)$ (left panel) and $(m_{Z''},g_D)$ (right panel) planes, satisfying the combined electroweak precision, scalar-sector, and flavor constraints. The horizontal black dashed lines indicate the reference values $g_R=g_D=0.5$.}
\label{FCNCgauge}
\end{figure}

Figure~\ref{FCNCgauge} displays the correlations between the heavy neutral gauge boson masses and the corresponding gauge couplings. In the left panel, the surviving configurations are predominantly concentrated at relatively small $g_R$, particularly for larger $m_{Z'}$. This behavior is consistent with the hypercharge matching condition, according to which larger $g_\mathcal{Y}$ corresponds to smaller $g_R$. In contrast, the right panel exhibits a positive correlation between the upper envelope of $m_{Z''}$ and $g_D$, reflecting the dependence of the heavy gauge boson masses on the $U(1)_D$ gauge coupling and the symmetry-breaking scales. While relatively light $Z''$ bosons can be accommodated over a broad range of $g_D$, the largest $Z''$ masses are associated with sizable $g_D$. These results demonstrate that the combined constraints accommodate a broad range of gauge couplings and heavy gauge boson masses. The density of the surviving points reflects the adopted sampling procedure and should not be interpreted as a statistical preference.

\section{\label{darkmatter}Majorana dark matter}
In the present model, the spontaneous breaking of $U(1)_D$ leaves an exact residual parity $P_D$, under which all particles are classified as either $P_D$ even or $P_D$ odd, as summarized in Tables~\ref{tab1} and \ref{tab2}. Since all SM fields are $P_D$ even, whereas the dark-sector fields are $P_D$ odd, the lightest neutral odd particle is stable and therefore constitutes a viable DM candidate. As discussed in the previous sections, the singlet scalars $\rho_{1,2}$ are assumed to be considerably heavier than the remaining dark-sector particles. Moreover, the neutral inert scalars $\mathcal R_{1,2}$ and $\mathcal I_{1,2}$ are subject to stringent constraints from direct-detection experiments~\cite{Cirelli:2005uq,Barbieri:2006dq,XENON:2023cxc,LZ:2024zvo,PandaX:2024qfu,XENON:2019rxp}. We therefore focus on the fermionic DM scenario in which the lighter Majorana state $N_1$ constitutes the observed DM abundance. Compared with conventional scotogenic models and several recent constructions~\cite{Krauss:2002px,Ma:2006km,VanDong:2023xbd,VanDong:2024lry,VanLoi:2024ptt,VanLoi:2025fmy}, the DM candidate in our model possesses additional gauge interactions mediated by the new neutral gauge bosons $Z'$ and $Z''$, as well as scalar interactions mediated by the neutral CP-even scalars. While the gauge portals predominantly determine the relic abundance, their tree-level contributions to DM--nucleon scattering cancel exactly in the zero-momentum-transfer limit. In contrast, the scalar portals provide nonvanishing tree-level contributions to spin-independent DM--nucleon scattering.

\begin{figure}[h]
\centering
\includegraphics[scale=0.9]{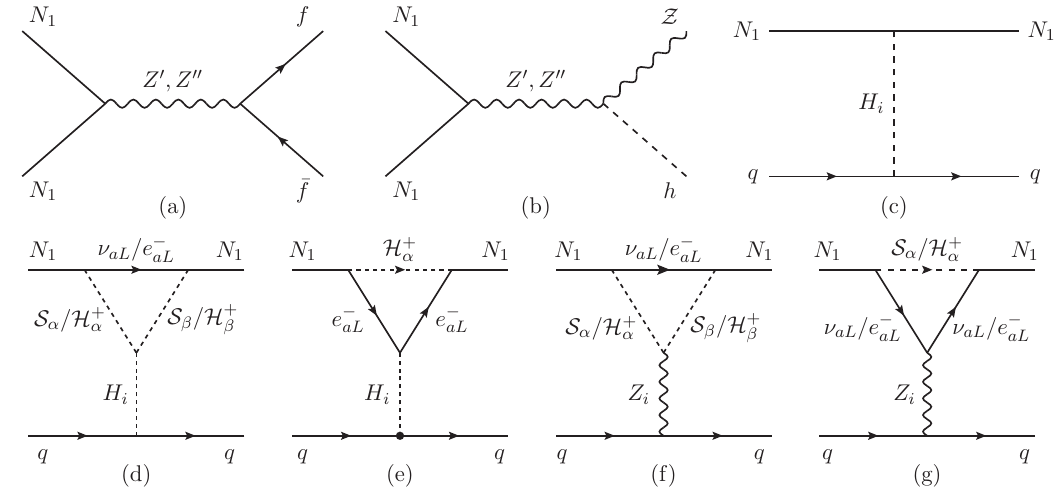}
\caption{Representative Feynman diagrams for DM annihilation (a,b) and DM scattering off quarks at tree level (c) and one-loop level (d--g). Here, $S_\alpha\in\{R_{1,2},I_{1,2}\}$, $H_i\in\{h,H_{1,2,3,4}\}$, and $Z_i\in\{\mathcal{Z},Z',Z''\}$.}
\label{PlotFeyDM}
\end{figure}

\subsection{Thermal relic abundance}
In the parameter region of interest, the relic abundance is predominantly determined by the gauge-mediated annihilation processes $N_1N_1\rightarrow Z',Z''\rightarrow f\bar f,\mathcal{Z}h$, as illustrated in Fig.~\ref{PlotFeyDM}(a,b), where $f$ denotes the physical SM fermion mass eigenstates. Our numerical investigation indicates that other annihilation channels, including those mediated by the neutral scalars, are either kinematically inaccessible or generally subdominant. Since $N_1$ is a Majorana fermion, its vector current vanishes identically. The $s$-wave contribution to the fermionic annihilation channels is helicity suppressed, such that the annihilation into light SM fermions is dominated by the $p$-wave contribution. For the $t\bar t$ final state, however, the large top-quark mass allows for a nonvanishing $s$-wave contribution. We thus retain both the $s$-wave and $p$-wave contributions, $\sigma v_{\rm rel}=a+bv_{\rm rel}^2$, where $a$ receives contributions predominantly from the $t\bar t,\mathcal{Z}h$ channels. At freeze-out, one has $\langle v_{\rm rel}^2\rangle\simeq6/x_F$, with $x_F\equiv m_{N_1}/T_F\simeq20-30$. In the limit $m_{N_1}\gg m_\mathcal{Z},m_h$ and neglecting all SM fermion masses except for the top-quark mass, the thermally averaged annihilation cross section is approximately given by
\bea
\langle \sigma v_{\rm rel}\rangle&\simeq& \frac{3g^4m_t^2}{32\pi c_W^4}\left|\frac{C_N^{Z'}G_A^{Z'}(t)}{m_{Z'}^2-4m_{N_1}^2}+\frac{C_N^{Z''}G_A^{Z''}(t)}{m_{Z''}^2-4m_{N_1}^2}\right|^2\left(1-\frac{m_t^2}{m_{N_1}^2}\right)^{1/2}\crn
&&+\frac{g^2m_{N_1}^2}{128\pi c_W^2m_\mathcal{Z}^2}\left|\frac{C_N^{Z'}C_{\mathcal{Z}h}^{Z'}}{m_{Z'}^2-4m_{N_1}^2}+\frac{C_N^{Z''}C_{\mathcal{Z}h}^{Z''}}{m_{Z''}^2-4m_{N_1}^2}\right|^2\left(1-\frac{m_\mathcal{Z}^2}{m_{N_1}^2}\right)^{1/2}\crn
&&+\frac{g^4m_{N_1}^2\langle v_{\rm rel}^2\rangle}{64\pi c_W^4}\sum_{i,j,f}\frac{N_C^f C_N^{Z_i}C_N^{Z_j}[G_V^{Z_i}(f)G_V^{Z_j}(f)+G_A^{Z_i}(f)G_A^{Z_j}(f)]}{(m_{Z_i}^2-4m_{N_1}^2)(m_{Z_j}^2-4m_{N_1}^2)},
\eea
where $N_C^f$ denotes the number of color degrees of freedom of the fermion $f$, $Z_{i,j}=Z',Z''$, and
\bea
C_N^{Z'}&=&C_{1R}^{Z'}c_\zeta^2+C_{2R}^{Z'}s_\zeta^2,\hs C_N^{Z''}=C_{1R}^{Z''}c_\zeta^2+C_{2R}^{Z''}s_\zeta^2,\crn
C_{\mathcal{Z}h}^{Z'}&\simeq&-vg_\mathcal{Y}c_\theta c_\varphi(gc_W+g_\mathcal{Y}s_Ws_\theta),\hs C_{\mathcal{Z}h}^{Z''}=C_{\mathcal{Z}h}^{Z'}|_{c_\varphi\to s_\varphi}.
\eea
As in the analysis of electroweak precision constraints, the quantities $G_{V,A}^{Z'}(f)$ and $G_{V,A}^{Z''}(f)$ denote the vector and axial-vector couplings in the fermion mass basis, with $f=e,\mu,\tau,u,c,t,d,s,b,\nu_i$. They are obtained from the corresponding gauge-eigenstate couplings by the unitary transformations that diagonalize the fermion mass matrices. For active neutrinos, we have $G_V^{Z_i}(\nu_i)=G_A^{Z_i}(\nu_i)=G_L^{Z_i}(\nu_{iL})$. Notice that the interference between the $Z'$- and $Z''$-mediated amplitudes is explicitly retained in the above expression.

The observed DM relic abundance, $\Omega_{\rm DM}h^2=0.120\pm0.001$, reported by the Planck Collaboration~\cite{Planck:2018vyg}, can be approximately reproduced using the relation
\be
\Omega_{\rm DM}h^2\simeq\frac{0.1~\mathrm{pb}}{\langle\sigma v_{\rm rel}\rangle}.
\ee
Since the dominant annihilation channels are governed by the gauge portals, the relic abundance is mainly controlled by the DM mass, the neutral gauge boson masses, and the corresponding gauge couplings. In our numerical analysis, we take $x_F=25$, corresponding to $\langle v_{\rm rel}^2\rangle=6/25$, and determine the DM mass by numerically solving the condition $\Omega_{\rm DM}h^2\simeq0.12$ for each set of input parameters. This procedure allows us to identify the DM mass solutions compatible with the observed relic abundance within the adopted approximation. In particular, the solutions close to the gauge boson resonances should be regarded as approximate, since finite-width effects and the full thermal averaging of the resonant annihilation cross section are not included.

\subsection{Direct detection}
The Majorana DM candidate $N_1$ can scatter elastically off nuclei through the exchange of the neutral gauge bosons $\mathcal{Z},Z',Z''$ and the CP-even neutral scalars. Since the vector current of a Majorana fermion vanishes identically, $\bar N_1\gamma^\mu N_1=0$, the gauge-mediated interaction is purely axial-vector on the DM side. The axial-vector interactions with quarks give rise to spin-dependent (SD) scattering, whereas the scalar interactions induce spin-independent (SI) scattering.

At low momentum transfer, the axial--axial part of the effective DM--quark interaction relevant for SD scattering is given by
\be
\mathcal L_{\rm eff}^{\rm SD}=\sum_q a_q(\bar N_1\gamma^\mu\gamma_5 N_1)(\bar q\gamma_\mu\gamma_5 q),
\ee
where $a_q=\frac{g^2}{4c_W^2}\sum_{Z_i=\mathcal{Z},Z',Z''}C_N^{Z_i}G_A^{Z_i}(q)/m_{Z_i}^2$, with $C_N^{Z_i}=C_{1R}^{Z_i}c_\zeta^2+C_{2R}^{Z_i}s_\zeta^2$ and $G_A^{Z_i}(q)$ denoting the axial-vector coupling of $Z_i$ to the quark mass eigenstate $q$. Although the coupling of $N_1$ to $\mathcal{Z}$ is suppressed by the neutral gauge boson mixing, the contribution from $\mathcal{Z}$ exchange cannot be neglected because of its relatively small mass.

To examine the combined contribution of the three neutral gauge bosons, we define the coupling vectors in the neutral gauge boson basis $(Z,Z_1,Z_2)$ as
\be
\mathbf C_N\equiv\begin{pmatrix}C_N^Z\\C_N^{Z_1}\\C_N^{Z_2}\end{pmatrix}
=\frac{2c_W}{g}c_{2\zeta}\begin{pmatrix}0\\rg_\mathcal{Y}/(2c_\theta)\\dg_D\end{pmatrix},\hs
\mathbf G_A(q)\equiv\begin{pmatrix}G_A^Z(q)\\G_A^{Z_1}(q)\\G_A^{Z_2}(q)\end{pmatrix}
=\begin{pmatrix}G_A^Z(q)\\G_A^{Z_1}(q)\\0\end{pmatrix},
\ee
where $C_N^V=C_{1R}^Vc_\zeta^2+C_{2R}^Vs_\zeta^2$ for $V=Z,Z_1,Z_2$, and $G_A^V(q)$ denotes the corresponding axial-vector coupling in the quark mass basis. The vanishing third component of $\mathbf G_A(q)$ follows from the fact that $Z_{2\mu}=C_\mu$ and all quarks are neutral under $U(1)_D$. Let $O$ be the orthogonal matrix that diagonalizes the neutral gauge boson mass-squared matrix, $O\mathcal M_0^2O^T=\mathrm{diag}(m_\mathcal{Z}^2,m_{Z'}^2,m_{Z''}^2)$. The coupling vectors in the physical neutral gauge boson basis $(\mathcal{Z},Z',Z'')$ are then given by $O\mathbf C_N$ and $O\mathbf G_A(q)$, respectively. Consequently,
$\sum_{Z_i=\mathcal{Z},Z',Z''}C_N^{Z_i}G_A^{Z_i}(q)/m_{Z_i}^2=\mathbf C_N^T(\mathcal M_0^2)^{-1}\mathbf G_A(q)$. On the other hand, the third column of $\mathcal M_0^2$ is given by $\mathcal M_0^2\mathbf e_3=4dg_D\La_1^2(0,rg_\mathcal{Y}/(2c_\theta),dg_D)^T$, where $\mathbf e_3=(0,0,1)^T$ and we have used $gt_W=g_\mathcal{Y}s_\theta$. Comparing this expression with $\mathbf C_N$ and using the symmetry of $\mathcal M_0^2$, we obtain $\mathbf C_N^T(\mathcal M_0^2)^{-1}=c_Wc_{2\zeta}/(2gdg_D\La_1^2)\mathbf e_3^T$. It follows that
\be
a_q=\frac{g^2}{4c_W^2}\mathbf C_N^T(\mathcal M_0^2)^{-1}\mathbf G_A(q)
=\frac{gc_{2\zeta}}{8c_Wdg_D\La_1^2}G_A^{Z_2}(q)=0.
\ee
Thus, the three gauge-mediated contributions exactly cancel in the zero-momentum-transfer limit. This cancellation is a consequence of the gauge charge assignments and the resulting structure of $\mathcal M_0^2$, rather than a particular choice of the model parameters. It remains valid when the contributions of $v_{1,2}$ to $\mathcal M_0^2$ are included, since they do not modify its third column. The cancellation also holds for the axial--vector interaction $(\bar N_1\gamma^\mu\gamma_5N_1)(\bar q\gamma_\mu q)$, since $G_V^{Z_2}(q)=0$.

On the other hand, the mixing between the neutral scalar fields gives rise to SI scattering at the tree level, as illustrated in Fig.~\ref{PlotFeyDM}(c). The corresponding effective interaction is written as
\be
\mathcal L_{\rm eff}^{\rm SI}=\sum_q b_q\bar N_1N_1\bar qq,
\ee
where $b_q=\sum_{H_i} y_{H_iN_1N_1}y_{H_iqq}/m_{H_i}^2$, with $H_i$ running over the five physical CP-even neutral scalars. Here, $y_{H_iN_1N_1}$ and $y_{H_iqq}$ denote the scalar couplings to the DM candidate and the physical quark mass eigenstates, respectively. The effective scalar coupling to a nucleon $\mathcal N=p,n$ is
\be
b_\mathcal N=m_\mathcal N\left[\sum_{q=u,d,s}f_{T_q}^\mathcal N\frac{b_q}{m_q}+\frac{2}{27}f_{T_G}^\mathcal N\sum_{q=c,b,t}\frac{b_q}{m_q}\right],
\ee
where $f_{T_q}^\mathcal N$ are the nucleon scalar form factors and $f_{T_G}^\mathcal N=1-\sum_{q=u,d,s}f_{T_q}^\mathcal N$. The resulting SI DM--nucleon scattering cross section is
\be
\sigma_{\rm SI}^\mathcal N=\frac{4\mu_\mathcal N^2}{\pi}|b_\mathcal N|^2,
\ee
where $\mu_\mathcal N=m_\mathcal N m_{N_1}/(m_\mathcal N+m_{N_1})$ is the reduced mass of the DM--nucleon system.

Additional contributions to both SI and SD scattering arise at the one-loop level through the Yukawa interactions of $N_1$ with leptons and inert scalars, as illustrated in Fig.~\ref{PlotFeyDM}(d--g). These Yukawa couplings are reconstructed for each DM solution by requiring consistency with the observed neutrino masses and mixing. Following the approach of Ref.~\cite{VanLoi:2025fmy}, generalized to the present particle spectrum, we estimate the loop-induced SI and SD scattering cross sections. For the numerical analysis, we employ the parameter sets satisfying the constraints discussed in the preceding sections, with the gauge couplings and symmetry-breaking scales lying in the ranges $0.3555\lesssim g_R\lesssim2$, $0.1280\lesssim g_D\lesssim2$, $1.086~\mathrm{TeV}\lesssim\La_1\lesssim40~\mathrm{TeV}$, and $10.096~\mathrm{TeV}\lesssim\La_2\lesssim60~\mathrm{TeV}$. We fix $r=d=1$, $v_1=0.01~\mathrm{GeV}$, $v_2=2~\mathrm{GeV}$, $\zeta=1.21184$, and $m_{N_2}/m_{N_1}=2.91394$. For the reconstruction of the light neutrino mass matrix, we fix $m_{N_3}=10^9~\mathrm{GeV}$, the lightest neutrino mass to $10^{-3}~\mathrm{eV}$, the two Majorana phases to zero, and the three angles entering the complex orthogonal parametrization to $(\pi/5,\pi/7,\pi/4)$. For DM--nucleon scattering, we use the scalar form factors $(f_{T_u}^p,f_{T_d}^p,f_{T_s}^p)=(0.020,0.026,0.118)$ and $(f_{T_u}^n,f_{T_d}^n,f_{T_s}^n)=(0.014,0.036,0.118)$, together with the spin fractions $(\Delta_u^p,\Delta_d^p,\Delta_s^p)=(0.78,-0.48,-0.15)$ and $(\Delta_u^n,\Delta_d^n,\Delta_s^n)=(-0.48,0.78,-0.15)$~\cite{Ellis:2000ds}.

Starting from 14338 parameter sets satisfying the electroweak, scalar-sector, and flavor constraints, we obtain 16901 DM mass solutions satisfying the observed relic abundance, $\Omega_{\rm DM}h^2=0.12$~\cite{Planck:2018vyg}, within the adopted approximation. All these solutions allow for a successful reconstruction of the light neutrino mass matrix with perturbative neutrino Yukawa couplings. The resulting DM masses lie in the range
\be
1.879~\mathrm{TeV}\lesssim m_{N_1}\lesssim36.607~\mathrm{TeV}.
\ee
The corresponding gauge couplings satisfy $0.3555\lesssim g_R\lesssim1.940$ and $0.1280\lesssim g_D\lesssim1.998$. The maximum absolute entry of the reconstructed neutrino Yukawa matrix varies from $6.10\times10^{-4}$ to $9.30\times10^{-2}$, well below the perturbativity limit adopted in our analysis.

\begin{figure}[h]
\centering
\includegraphics[scale=0.88]{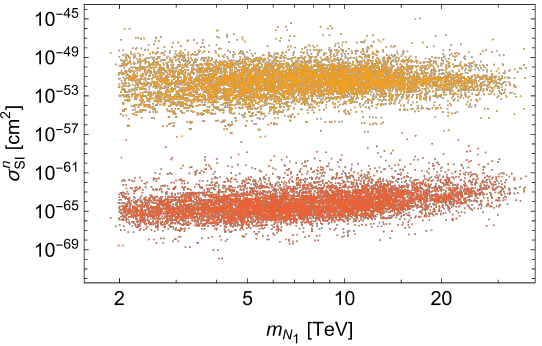}
\includegraphics[scale=0.88]{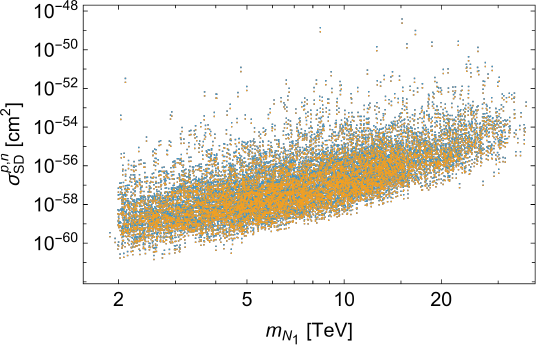}
\caption{SI DM--neutron (left panel) and SD DM--nucleon (right panel) scattering cross sections as functions of the DM mass $m_{N_1}$. In the left panel, the upper and lower bands correspond to the tree-level and loop-induced contributions, respectively, showing the minimum and maximum cross sections obtained for each DM mass solution. In the right panel, the blue and orange points correspond to the loop-induced DM--proton and DM--neutron scattering cross sections, respectively. The 16901 DM mass solutions reproduce the observed relic abundance within the adopted approximation and satisfy the neutrino mass and mixing constraints.}
\label{DM}
\end{figure}

In the left panel of Fig.~\ref{DM}, the upper and lower bands represent the tree-level SI contribution mediated by the CP-even scalars and the one-loop contribution induced by the scalar triangle diagrams, respectively. The corresponding DM--neutron scattering cross sections lie in the ranges
\bea
4.54\times10^{-59}~{\rm cm}^2&\lesssim&\sigma_{\rm SI,tree}^n\lesssim1.15\times10^{-45}~{\rm cm}^2,\\
1.23\times10^{-70}~{\rm cm}^2&\lesssim&\sigma_{\rm SI,loop}^n\lesssim2.41\times10^{-57}~{\rm cm}^2.
\eea
For each DM mass solution, we compare the maximal loop-induced SI cross section with its maximal tree-level counterpart. The resulting ratio ranges from $1.32\times10^{-21}$ to $5.45\times10^{-2}$, with a median value of $1.86\times10^{-13}$. The radiative contribution is therefore strongly suppressed relative to the tree-level contribution over most of the parameter space, as reflected by the separation between the two bands. Nevertheless, the relative importance of the radiative contribution can increase considerably in regions where the tree-level amplitude is suppressed. In such regions, interference between the tree-level and loop-induced amplitudes may become relevant. The two contributions displayed in Fig.~\ref{DM} are evaluated separately.

For comparison, the XENON1T and LUX-ZEPLIN experiments have reported minimum upper limits on the SI DM--nucleon scattering cross section of $4.1\times10^{-47}~{\rm cm}^2$ and $2.1\times10^{-48}~{\rm cm}^2$, respectively~\cite{XENON:2018voc,LZ:2024zvo}. These limits become weaker at larger DM masses. In the multi-TeV mass region considered here, most of the tree-level predictions lie well below the current experimental sensitivity, whereas the loop-induced contribution is entirely beyond the reach of current direct detection experiments.

In the right panel of Fig.~\ref{DM}, the blue and orange points represent the loop-induced SD DM--proton and DM--neutron scattering cross sections, respectively. The corresponding cross sections lie in the ranges
\bea
2.33\times10^{-61}~{\rm cm}^2&\lesssim&\sigma_{\rm SD,loop}^p\lesssim3.86\times10^{-49}~{\rm cm}^2,\\
1.45\times10^{-61}~{\rm cm}^2&\lesssim&\sigma_{\rm SD,loop}^n\lesssim2.40\times10^{-49}~{\rm cm}^2.
\eea
Unlike the SI case, the tree-level SD contribution vanishes exactly in the zero-momentum-transfer limit. The predicted SD cross sections lie well below the current upper limits from LUX-ZEPLIN~\cite{LZ:2024zvo}, PandaX-4T~\cite{PandaX:2024qfu}, and XENON1T~\cite{XENON:2019rxp}, as well as the projected sensitivities of DARWIN~\cite{Schumann:2015cpa}, PandaX-xT~\cite{PANDA-X:2024dlo}, and LUX-ZEPLIN~\cite{LZ:2018qzl}. This strong suppression is attributed to the exact cancellation of the tree-level gauge-mediated contributions and the small neutrino Yukawa couplings entering the radiative contribution. Consequently, SD scattering provides a much less promising avenue for probing the DM candidate than tree-level SI scattering. We emphasize that the radiative contributions presented here are estimates of the specified loop diagrams rather than the results of a complete one-loop calculation.

\section{\label{conclusion}Conclusion}
In this work, we have established a unified framework in which flavor hierarchies, neutrino masses, and dark matter are intrinsically connected through the hypercharge splitting $U(1)_Y\to U(1)_\mathcal{Y}\times U(1)_R$ and the dark gauge symmetry $U(1)_D$. The residual symmetry of $U(1)_D$ plays a central role in the radiative generation of hierarchical VEVs, the scotogenic contribution to neutrino masses, and the stability of Majorana dark matter candidate. The observed fermion masses and mixing parameters are successfully reproduced without strongly hierarchical Yukawa couplings.

Our numerical analysis identifies parameter regions compatible with electroweak precision and flavor constraints, with promising prospects for probing heavy neutral gauge bosons at future hadron colliders. The observed DM relic abundance can be successfully accommodated for DM masses between approximately $1.88$ and $36.6$ TeV within the adopted approximation. A distinctive prediction of the model is the exact cancellation of tree-level gauge-mediated DM--nucleon scattering at zero momentum transfer. Consequently, spin-dependent scattering is strongly suppressed, whereas scalar-mediated spin-independent scattering can approach current experimental limits, offering a promising avenue for testing the model.

\section*{Acknowledgements}

This research is funded by the Vietnam National Foundation for Science and Technology Development (NAFOSTED) under Grant No. NAFOSTED-TT-NCB-DL-2026-066. AECH
is supported by ANID-Chile FONDECYT 1261103, 1241855, ANID Millennium Science Initiative Program $ICN2019\_044$, ANID CCTVal CIA250027 and ICTP through the Associates Programme (2026-2031). AECH thanks IOP for hospitality.

\bibliographystyle{JHEP}

\bibliography{combine}

\end{document}